\documentclass[trackchanges, twocolumn]{aastex701}
\usepackage{amsmath}

\begin{document}

\title{Interpreting Kepler-12b’s Asymmetric NIRSpec/PRISM Transmission Spectrum with 2-D Microphysical Cloud Modeling}

\author[orcid=0000-0002-2984-3250,sname='Thomas Kennedy']{Thomas D. Kennedy}
\affiliation{Department of Astronomy, University of Michigan, 1085 S University Ave, Ann Arbor, MI 48109, USA}
\email[show]{thomak@umich.edu}  

\author[orcid=0000-0001-8342-1895]{Maria Steinrueck} 
\altaffiliation{51 Pegasi b Fellow}
\affiliation{Department of Astronomy \& Astrophysics, University of Chicago, Chicago, IL 60637, USA}
\email{msteinrueck@uchicago.edu }

\author[orcid=0000-0002-8658-3811]{Wolf Cukier}
\affiliation{Department of Astronomy \& Astrophysics, University of Chicago, Chicago, IL 60637, USA}
\email{wcukier@uchicago.edu}

\author[orcid=0000-0002-8956-2047]{Dominic Samra}
\affiliation{Department of Astronomy \& Astrophysics, University of Chicago, Chicago, IL 60637, USA}
\email{dsamra@uchicago.edu}

\author[orcid=0000-0003-3963-9672]{Emily Rauscher}
\affiliation{Department of Astronomy, University of Michigan, 1085 S University Ave, Ann Arbor, MI 48109, USA}
\email{erausche@umich.edu}

\author[orcid=0000-0002-0931-735X]{Måns Holmberg}
\affiliation{Space Telescope Science Institute, 3700 San Martin Drive, Baltimore, MD 21218, USA}
\email{mholmberg@stsci.edu}  

\author[orcid=0000-0002-4997-0847]{Duncan Christie}
\affiliation{Max Planck Institute for Astronomy, K\"onigstuhl 17, D-69117 Heidelberg, Germany}
\email{christie@mpia.de}

\author[orcid=0009-0009-1816-1586]{Jacob A. Weglarz}
\affiliation{Department of Astronomy \& Astrophysics, University of Chicago, Chicago, IL 60637, USA}
\affiliation{Astronomy Department, University of Maryland, College Park, 4296 Stadium Dr., College Park, MD 20742 USA}
\email{jweglarz@umd.edu}

\author[orcid=0000-0002-2454-768X]{Arjun B. Savel}
\affiliation{Astronomy Department, University of Maryland, College Park, 4296 Stadium Dr., College Park, MD 20742 USA}
\affiliation{Department of Astronomy, California Institute of Technology, 1200 E. California Blvd., Pasadena, CA 91125, USA}
\email{savel@caltech.edu}

\author[orcid=0000-0001-8236-5553]{Matthew C.\ Nixon}
\altaffiliation{51 Pegasi b Fellow}
\affiliation{School of Earth and Space Exploration, Arizona State University, Tempe, AZ, USA}
\email{matthewnixon@asu.edu}

\author[0000-0003-1656-011X]{Christopher P. Wirth}
\affiliation{Department of Astronomy \& Astrophysics, University of Chicago, Chicago, IL 60637, USA}
\email{cwirth@uchicago.edu}

\author[orcid=0009-0002-8461-6111,sname='Pan']{Yanbo Pan}
\affiliation{Department of Astronomy, University of Virginia, 530 McCormick Road, Charlottesville, VA 22904, USA}
\email{war8sk@virginia.edu}

\author[orcid=0000-0002-4250-0957]{Diana Powell}
\affiliation{Department of Astronomy \& Astrophysics, University of Chicago, Chicago, IL 60637, USA}
\email{diana.powell@uchicago.edu}

\author[orcid=0000-0001-9513-1449]{Néstor Espinoza} 
\affiliation{Space Telescope Science Institute, 3700 San Martin Drive, Baltimore, MD 21218, USA}
\email{nespinoza@stsci.edu}


\email{thomak@umich.edu}
\newcommand{\kzz}{K_{\rm{zz}}}
\newcommand{\alo}{$\text{Al}_2\text{O}_3\text{[s]}$}
\newcommand{\tio}{$\text{TiO}_2\text{[s]}$}
\newcommand{\fe}{$\text{Fe[s]}$}
\newcommand{\forst}{$\text{Mg}_2\text{SiO}_4\text{[s]}$}
\newcommand{\carmapy}{\texttt{CARMApy}}
\newcommand{\carma}{\texttt{CARMA}}
\defcitealias{Holmberg2026placeholder}{H26}

\begin{abstract}

JWST transmission spectroscopy can resolve differences between the morning and evening limbs of tidally locked exoplanets, providing new constraints on three-dimensional atmospheric structure and cloud formation. Recent NIRSpec/PRISM observations of the hot Jupiter Kepler-12b by Holmberg et al. revealed a strongly muted morning-limb spectrum, a clear evening limb, and a large retrieved temperature contrast. We investigate whether this asymmetry can be reproduced in forward models by post-processing temperature and wind outputs from a three-dimensional General Circulation Model with 2-D \carmapy\ microphysical cloud simulations and generating limb-resolved transmission spectra with \texttt{PICASO}. Motivated by previous work inferring low atmospheric metallicity, we explore atmospheric metallicities of 0.1, 0.3, and 1.0 Z$_\odot$, as well as several strengths of vertical mixing. While our GCMs cannot match the magnitude of the temperature contrast inferred from the observations, our low-metallicity microphysics models can roughly match the spectra and reproduce the asymmetric cloud coverage, as long as \forst\ is the dominant cloud species. Including predicted \alo\ opacity produces clouds on both limbs and over-mutes the evening limb spectra. Comparisons with one-dimensional calculations show that longitudinal advection substantially depletes evening limb \forst. In contrast, 1-D models predict more clouds on the evening limb, strongly discrepant with the observations, demonstrating the importance of 2-D transport in the interpretation of these data. These results demonstrate the constraining power of limb-resolved measurements from JWST on cloud microphysics and atmospheric models.

\end{abstract}



\section{Introduction}

Transmission spectra contain a wealth of information on planetary atmospheric composition and physics. This is especially true for hot Jupiters, for which the signal is greatest. Since early transmission spectra of hot Jupiters, clouds have been an impactful source of opacity in their atmospheres \citep[e.g.][]{Charbonneau2002HD209, Pont2008, Sing2016}, muting gas-phase features and inducing scattering slopes at short wavelengths. More recently, the precision of mid-infrared spectra from JWST/MIRI have enabled observations of cloud species-specific absorption features \citep[so far, evidence points to silicates, e.g.][]{Grant2023, Inglis2024, Dyrek2024, Chubb2026}. 

While transmission spectra are often interpreted assuming a homogeneous, 1-dimensional atmosphere, General Circulation Models (GCMs) have long predicted differences in temperature and chemistry between the two limbs, primarily driven by the dominant dynamical pattern on these worlds, the eastward equatorial jet \citep[see][for a review]{Showman2020}. The first observational evidence for asymmetric limbs in transmission came from ground-based high-resolution spectroscopy, where planetary rotation Doppler-shifts the morning and evening limbs in opposite directions and changes which regions are in view over the course of the transit. Time-resolved velocity shifts and species-dependent signal strengths have now revealed limb asymmetries in a growing number of (ultra-)hot Jupiters \citep[e.g.][]{Ehrenreich2020, Kesseli2022, Prinoth2023, Hood2024, Wardenier2024, Lenhart2026}. JWST's precision and stability now enable a complementary approach from space, decomposing the transit into separate morning and evening spectra with broad wavelength coverage \citep{Espinoza2024, Murphy2024, Alderson2026}.

Of particular interest in this work, these temperature asymmetries lead to differences in predicted limb cloud coverage and properties \citep[e.g.][]{LineParmentier2016, Powell2019, Roman2021, Carone2026}. The physical picture is that clouds condense across the nightside, persist on the cooler morning limb, then evaporate across the hot dayside and warmer evening limb. Several JWST limb-resolved transmission measurements have now found cooler and more spectrally muted morning limbs relative to evening limbs, a direct confirmation of cloud asymmetry \citep{Espinoza2024, Murphy2024,Murphy2025, Tada2025, Mukherjee2026, Fu2025, Wang2026}.

These measurements provide a powerful probe of atmospheric structure and physics. While 3-D models have painted a broadly consistent picture of hot Jupiter circulation and climate over the past decades, these atmospheres are complex systems governed by an array of physical processes, and a comprehensive understanding remains elusive \citep{Showman2020}. Clouds in particular are governed by remarkably complex and under-constrained physics \citep[see e.g.][]{Gao2021review, Helling2022review}. In response to this complexity, a broad range of cloud models has been developed, from prescribed clouds and equilibrium models to full microphysical models. Of these, microphysical models have the most predictive power, modeling the formation, growth, and evaporation self-consistently to predict cloud properties. They are also the most computationally expensive, limiting the amount of parameter exploration that can be done. Further, the microphysical rates that underpin the models rely on estimated physical parameters, some of which have significant uncertainty in the absence of lab measurements \citep[e.g.][]{Fortney2016labwhitepaper, Gao2020, PowellZhang20242DCARMA}. Grounding these models by comparing to observables is therefore important both for inferring a physical picture of cloud formation on exoplanets and for ensuring model-data consistency.

Recently, \cite{Holmberg2026placeholder} (hereafter \citetalias{Holmberg2026placeholder}) presented an analysis of two JWST NIRSpec/PRISM transmission spectra of Kepler-12b, an inflated hot Jupiter with T$_{\rm{eq}}\sim1520$\ K, a 4.44 day orbital period, and mass of 0.43 M$_{\rm{J}}$, and radius of 1.68 R$_{\rm{J}}$. They found strong variations between the two limbs of the planet, as well as statistically significant evidence for temporal variability at the 50 ppm level. They retrieved a sub-solar metallicity ($\sim$0.1 Z$_{\odot}$) and a limb temperature contrast of $650_{-140}^{+130}$~K, the largest measured to date. Additionally, they found strong evidence for clouds on the morning limb and no evidence for clouds on the evening limb, qualitatively consistent with the theoretical framework described earlier and previous measurements. 

Here, we perform a complementary forward-model-based analysis of the same spectra, with an emphasis on explaining the spectral signature of asymmetric clouds. To do this, we post-process temperature structures from cloud-free 3-D general circulation models of Kepler-12b with the pseudo-2-D cloud microphysics model \carma\ to predict the cloud distributions from first principles, varying both the planetary metallicity and the strength of diffusive mixing. 

In Section \ref{sec:methods} we describe the methodology used for the forward models. In Section \ref{sec:results}, we present the results of the simulations, compare to the transmission spectra, and assess the impact of 2-D transport and time variability on our results. In Section \ref{sec:discussion} we comment on the implications of our results and some limitations of our modeling. Finally, we present our conclusions in Section \ref{sec:conclusion}.

\section{Methods}\label{sec:methods}
In this work, we link three models of differing dimensionality and complexity to interpret the limb asymmetries of Kepler-12b. We start by running 3-D models with the RM-GCM \citep{Rauscher2010,Rauscher2012,RM-GCM} to predict the temperature and wind conditions on the planet. Next, we use those result as inputs to the cloud microphysics code \carmapy\ \citep{Cukier2026carmapy}, to predict the 2-D cloud distributions. Finally, we condense that information down to two 1-D profiles on the morning and evening limbs and generate transmission spectra using \texttt{PICASO} v4.0 \citep{Mang2026PICASO4, Batalha2019PICASO1}.

\subsection{Temperature and Winds from the RM-GCM}
To set the background temperature conditions and equatorial jet strength needed for \carma\ post-processing, we ran two 3-D, cloud-free models of Kepler-12b with the RM-GCM v6.0 \citep{Rauscher2010, Rauscher2012, RM-GCM}. The dynamical core of the RM-GCM, inherited from the Intermediate General Circulation Model \citep[iGCM3;][]{HoskinsSimmons1975}, solves the primitive equations of meteorology using a spherical harmonic representation horizontally and a vertical grid with 65 layers uniformly spaced in log pressure. All models presented here are drag-free, aside from the numerical hyperdissipation applied to prevent the build up of noise on the smallest scales. The dynamical core is coupled to a radiative transfer module that computes heating and cooling rates in each column and layer, producing the pressure gradients that drive the winds.

For this work, we used (and implemented for the first time in the RM-GCM) the well-known ``correlated-k'' method for gaseous opacities \citep{Goody1989, LacisOinas1991}, which has long been used in 1- and 3-D models of exoplanet atmospheres \citep[e.g.][]{Burrows1997, Showman2009, Amundsen2016, Lee2021}. We use the same core radiative transfer solver \citep[based on][]{Toon1989} as in previous versions of the RM-GCM, only the number and characteristics of the pseudo-monochromatic channels have changed. The correlated-k method breaks the spectrum into wavelength bins \citep[here, the eleven bins of][]{Kataria2013}, then subdivides these wavelength bins into pseudomonochromatic channels grouped by opacity strength. This simplifies the opacity function from tens of thousands of lines into hundreds of statistical channels. The fundamental assumption of this method is that the opacity spectrum is strongly correlated vertically (e.g. the lines and continuum always fall at roughly the same wavelengths at every point in the column considered, regardless of pressure and temperature). The Planck function and incident stellar irradiation are treated as constant within each spectral bin, and from there, fluxes are calculated through each channel entirely independently. The fluxes are then integrated across the bin and summed over all bins to compute the total layer heating and cooling rates. To simplify this integral, within each bin we use eight Gauss points to sample the inverse of the opacity cumulative distribution function in each bin, as in many past studies \citep[e.g.][]{Showman2009, Mukherjee2023}. We benchmark our correlated-k implementation in Appendix \ref{sec:benchmark}.

We use the pre-computed k-coefficient tables of \cite{Marley2021}, retrieved from \cite{lupu2021}, for the opacities themselves (already sampled at the same eight Gauss points by those authors). These tables include pre-mixed opacities from C$_2$H$_2$, C$_2$H$_4$, C$_2$H$_6$, CH$_4$, CO, CO$_2$, CrH, Fe, FeH, H$_2$, H$_3^+$, H$_2$O, H$_2$S, HCN, LiCl, LiF, LiH, MgH, N$_2$, NH$_3$, OCS, PH$_3$, and SiO, in addition to alkali metals (Li, Na, K, Rb, and Cs). Abundances of absorbers are set assuming equilibrium chemistry on a pressure-temperature grid (73 linearly spaced temperatures from 75 to 4000 K, 20 pressures logarithmically spaced from 1 $\mu$bar to 1000 bar). Within the GCM, these opacities are interpolated logarithmically in pressure and linearly in temperature at each point in the atmosphere to set opacities within each channel. In the equilibrium temperature regime of Kepler-12b, thermal inversions are not typically observed, implying severe depletion or absence of gas-phase TiO and VO \citep{Baxter2020inversions, Mansfield2021, Roth2024}. We therefore exclude TiO and VO opacity from the GCM radiative transfer.

We ran two models, assuming both solar and one tenth of solar metallicity, as motivated by the retrieval results of \citetalias{Holmberg2026placeholder}, and a C/O ratio of 0.458 \citep[using the solar abundances of][]{Lodders2010}. Additionally, to add an intermediate case, we average the temperature and wind structures from these two models to approximate a 0.3 $Z_{\odot}$ model. This treatment is inexact, but given the broad similarity of the two models we ran, we expect it to be a reasonable approximation of a real model (see Figure \ref{fig:temperature}). The GCM models were run with 4800 dynamical timesteps per orbit (for a dynamical timestep of $\sim$80 seconds) and radiative heating rates updated every 4 dynamical timesteps, with pressures ranging from 100 bar to 10 $\mu$bar across 65 layers. Models used T31 horizontal resolution, comparable to $\sim$4$^\circ$ gridded resolution at the equator. Each GCM model was initialized from a single planet-mean temperature profile with no winds computed using the radiative-convective equilibrium module of \texttt{PICASO} \citep{Mukherjee2023}. The initial condition differs for the two metallicities based on the RCE solution of PICASO, producing a hotter interior for the solar metallicity model. This also sets the temperature in the final deep atmosphere, which does not have enough runtime to evolve away from the initial condition. Both in the GCM and in setting the initial condition, a high intrinsic temperature of 590 K was assumed, based on Equation 3 of \citet{Thorngren2019Tint} and the equilibrium temperature \citep[Kepler-12\,b is highly inflated,][]{Fortney2011}. GCMs were run for a total of 1000 planet orbits, long enough for the atmosphere to converge to a pseudo-steady state for $P\lesssim1$ bar (evaluated based on the convergence of the distribution of kinetic energy by layer). Based on the similar mass, effective temperature, and metallicity of Kepler-12 to the Sun, we assume a spectral irradiance matching the solar spectrum \citep{ASTM_E490-00}, scaled to the equilibrium temperature of Kepler-12b. Assumed planetary parameters are displayed in Table \ref{tab:p_params}.

\begin{table}
    \centering
    \hspace{-2.5cm}
    \centering
    \begin{tabular}{|l|c|c|c|}
        \hline
        Parameter & Symbol & Value & Unit \\
        \hline
        Equilibrium temperature&$T_{\mathrm{eq}}$ & 1520 & K \\
        \hline
        Planetary radius & $R_{p}$ & 1.68 & R$_J$\\
        \hline
        Gravitational acceleration & $g$ & 3.79 & m s$^{-2}$\\
        \hline
        Orbital period & $P_{\mathrm{orb}}$ & 4.44 & days\\
        \hline
        Intrinsic Temperature & $T_{\mathrm{int}}$ & 590 & K \\
        \hline
    \end{tabular}
    \caption{Planetary parameters assumed for our GCM runs of Kepler-12b. $R_{\rm{P}}$ and $T_{eq}$, the zero-albedo equilibrium temperature, was computed from the $R_{\rm{p}}/R_*$, R$_*$, and T$_{\rm{eff, *}}$ values in \citetalias{Holmberg2026placeholder}. The planetary mass from \citet{Fortney2011} was additionally used to derive $g$, and $P$ is from \citetalias{Holmberg2026placeholder}. The intrinsic temperature was set using Equation 3 of \citet{Thorngren2019Tint} with the derived T$_{\rm{eq}}$.}
    \label{tab:p_params}
\end{table}

The temperature and wind outputs presented here and used for \carma\ post-processing were time-averaged over the final orbit. To produce the input to \carma, which models the equatorial region of the atmosphere where dynamics are dominated by the jet, we additionally averaged the temperature and eastward wind within 20$^\circ$ of the equator (the approximate extent of the jet) for each longitude and pressure level. Before passing it into \carma, we truncated the final result to only include regions with P $\leq3$ bar (still well below the cloud base) for computational expediency.

\subsection{2-D Cloud Microphysics with \carmapy}
A recent, detailed description of \carma\ and \carmapy\ can be found in \cite{Cukier2026carmapy}, but for completeness we summarize its functionality here. \carmapy\ is an open-source Python wrapper of the \texttt{exoCARMA} code \citep{Gao2018SedimentationEfficiencyCondensation, Powell2018FormationSilicateTitanium, PowellZhang20242DCARMA}, which is itself descended from \carma\ v3.0 \citep[Community Aerosol and Radiation Model for Atmospheres][]{Turco1979OneDimensionalModelDescribing, Toon1988MultidimensionalModelAerosols, Bardeen2008NumericalSimulationsThreedimensional}. Given a column pressure--temperature structure, \carma\ models the nucleation, growth, and evaporation rates of various cloud species, coupled to a prescription for mixing and settling, to predict the cloud properties everywhere in the column as a function of time. Nucleation rates are computed following classical nucleation theory \citep{Pruppacher2010}. \carma\ resolves the particle size distribution with a ``bin-scheme'' approach, allowing mass to flow between bins and size-dependent effects to be self-consistently accounted for. We employ 80 logarithmically-spaced radius bins from 1 \AA\ to 1 cm (i.e., each bin has twice the mass per particle of the previous one), and evolve the number density within each bin with time. While \carma\ is capable of modeling coagulation, in past work with \carma\ its inclusion had only minor impacts on cloud properties and significantly increased computational cost \citep{Powell2018FormationSilicateTitanium}, so we choose not to include it in the simulations presented here.

Homogeneous nucleation, the formation of cloud seeds directly from the gas phase, adds particles to these bins. Condensation and evaporation shift particles between the bins by growing and shrinking them, respectively. Heterogeneous nucleation, wherein a cloud species nucleates on top of a seed species, reassigns particles from the species providing the nucleation surface to the nucleating species, which typically comprises the vast majority of the mixed particle's mass. The mass fraction of the core seed is tracked for heterogeneously nucleated particles, and if evaporation removes all of the shell mass, the particle is reassigned back to the seed species. When a species is allowed to nucleate both homogeneously and heterogeneously, particles coming from these two formation pathways are tracked separately (this only applies to Fe in these models). Vertical transport through the 1-D column is parameterized by a pressure-dependent diffusion parameter $K_{zz}(P)$ affecting both gas and clouds, and size-dependent gravitational settling of cloud particles. The combination of these processes determines what particles can remain at a given pressure level after condensing and set the available gas reservoir for forming those particles. In this work, following \cite{Gao2020, GaoPowell2021, PowellZhang20242DCARMA}, we apply a constant 0.5 eV for the desorption energy of all cloud species \citep[but we note that this differs from the \carmapy\ default, which uses half the latent heat of evaporation of a single molecule;][]{Cukier2026carmapy}.

As a boundary condition, the gaseous abundance of all cloud-forming material at the model's bottom boundary is fixed based on prescribed elemental abundances and equilibrium chemistry using the pressure and temperature conditions at each species' cloud base at the substellar point using \texttt{pyfastchem} \citep{Stock2022pyfastchem}. To adjust metallicity within \carma, we scale the elemental abundances relative to solar for every element other than H and He prior to computing the cloud-base molecular abundances with \texttt{pyfastchem}.
For \forst\ and \alo, the substellar point is not always cool enough for equilibrium cloud formation at any pressure (the mechanism we use to estimate a cloud base). If no substellar equilibrium cloud base exists, we default to the equilibrium gas-phase abundance at the top of the atmosphere. The equilibrium abundances of both species are constant within 5\% at the substellar point for all $P<10$ bar in affected models, so this choice does not impact our results. Cloud-forming gas concentrations are initialized to this value between the bottom boundary and the \tio\ cloud base, and zero everywhere else in the domain, and cloud-forming material subsequently diffuses up through the atmosphere.

In 2-D mode, employed for the majority of the simulations here, the column temperature structure additionally evolves with time to mimic advection of clouds around the equator with a constant jet velocity, as in \cite{PowellZhang20242DCARMA}. This approach assumes that the jet velocity is constant with pressure and longitude at cloud-forming altitudes, and non-zonal flows are neglected. In our GCMs we find only small vertical variations in jet speed above the base of the cloud deck, justifying the former assumption. We use jet velocities of 3.3, 3.8, and 4.3 km/s for the 0.1, 0.3, and 1.0 Z$_{\odot}$ cases. In this mode, different time steps correspond to different longitudes, so averages are taken over a set of timesteps, sampling each longitude $\sim300$\ times for all results presented here.

\subsubsection{\carmapy\ model suite}
Using the two GCM outputs and one interpolated pseudo-GCM output, we ran 9 base 2-D \carma\ models. We varied atmospheric metallicity ($Z = 0.1,\,0.3,\,\text{and}\,1.0\, Z_{\odot}$) and vertical mixing ($\kzz(P) = 0.1,\,0.3,\,\text{and}\,1.0\,  {\kzz}_{\text{, fid}}$). We take the profile of \cite{GaoPowell2021}, based on fits to passive tracer results in a $T_{\rm{eq}}$=1500 K GCM following \cite{Parmentier2013}, as our fiducial profile:

\begin{equation}
{\kzz}_{\text{, fid}}(P)=
\begin{cases} 
  5\times10^8 & P_{\rm{bar}}\geq 1 \\
  5\times10^8 / P_{\rm{bar}}^{0.3} & P_{\rm{bar}} < 1
\end{cases}
\end{equation}
in cm$^2$/s. This tracer-derived mixing strength (which comes from a different model to the GCM presented here) is roughly a factor of 30 times weaker than would be predicted by applying the mixing length theory scaling relation $\kzz = wH$, where $w$ is the root-mean-square vertical velocity in each layer and $H$ is the pressure scale height, to our GCM outputs. This is qualitatively consistent with past comparisons between these methods \citep[see, e.g.][]{Parmentier2013, Powell2019}.
Each of these models were run for an initial 4 $\times$ 10$^{10}$ s, chosen to match the full-model-domain mixing timescale for the lowest-K$_{zz}$ models. After this, we consider the models to be converged, such that subsequent changes in the model with time represent intrinsic variability around the equilibrium cloud state. After convergence was reached, we continued the runs to evaluate variability on different timescales, with four additional outputs each spaced by 10$^7$, 10$^8$, and 10$^9$ s for a total of twelve more snapshots per model (see Section \ref{sec:variability}). All 2-D results presented here are averaged over $\sim$300 samples per longitude, representing a time average over $\sim$8 planet orbits. For all these models, the timestep is 10$^3$ s (short enough that no columns are skipped in the advection). In all runs, we allow for the homogeneous nucleation of \tio\,and \fe, and heterogeneous nucleation of \alo, \forst, and \fe\ (all on \tio), based on past work with \carma\ identifying these as relevant condensates in this temperature regime \citep{Powell2019, Gao2020}. Here, we have chosen \forst\ as the representative silicate condensate, which could alternatively be replaced by either SiO$_2$[s] or MgSiO$_3$[s]. There is some evidence for each of these from MIRI spectra of exoplanetary atmospheres, though SiO$_2$ is the only one confidently detected so far \citep{Grant2023, Inglis2024, Dyrek2024, Chubb2026}.

To isolate the influence of the jet on the cloud properties, we ran a complementary suite of 1-D models over the same parameter space with the same time-stepping. The setup is nearly identical to the 2-D cases, but instead of a time-evolving temperature structure motivated by the GCM zonal jet speed, the temperatures are static and set purely by the GCM temperature structure for a given longitude. We only ran 1-D models for longitudes within 15 degrees of the terminators (7 columns per terminator). 

\subsection{Transmission Spectra with \texttt{PICASO}}
\carma\ outputs the full particle size distribution for each cloud species, at each longitude and pressure. From this output, we compute cloud opacities for each bin with Mie theory using \texttt{pymiescatt} \citep{SUMLIN2018127pymiescatt}, assuming that all particles are compact spheres, consistent with the \carma\ assumptions. The sources of the refractive indices used to compute each cloud's opacity can be found in \citet{Cukier2026carmapy}. For heterogeneously nucleated particles (containing a small \tio\,core surrounded by a more massive shell of another species), we assume the entire particle is composed of the coating species when computing the cloud optical properties. Consistent with the assumptions of the \carma\ framework, we do not consider the optical properties of mixed grains, which can in some cases have a large impact on optical properties compared to the homogeneous particles we consider \citep{Kiefer2024}. Gas abundances are set assuming gas-phase equilibrium chemistry \citep[using \texttt{pyfastchem}, ][]{Stock2022pyfastchem}. We do not account for depletion of any gas species by condensation. The temperature, cloud opacity and gas abundances are then averaged along isobars within 10$^\circ$ of each terminator and passed into \texttt{PICASO} v4.0 \citep{Mang2026PICASO4, Batalha2019PICASO1} to generate the transmission spectra of the morning and evening limbs. We tested that the results are not sensitive to the averaging range between $\pm5^\circ$ and $\pm15^\circ$. We include gas-phase opacity from OH, H$_2$, H$_2$O, H, O, CH, C, CH$_2$, CH$_3$, CH$_4$, CO, CO$_2$, O$_2$, N, NH, CN, HCN, NO, NH$_2$ N$_2$, NH$_3$, SH H$_2$SO$_4$, H$_2$S, S, S$_2$ , SO, CS, COS, CS$_2$, NS, SO$_2$, S$_4$, S$_8$, S$_3$, S$_2$O, Ti, TiO$_2$, TiH, TiC$_2$, TiN, V, He, Na, K, H-, H+, e-, and FeH. For consistency with our GCM modeling, we omit opacity from TiO and VO, but note that this omission makes negligible difference on the spectra, regardless of clouds. We initially assume a reference pressure of 1 bar corresponding to the radius of 1.68 R$_{J}$, but allow for a uniform offset when comparing our model spectra to the JWST data due to the uncertainty in this quantity. Additionally, due to the strong covariance in the data between the two limbs at each wavelength, the difference in shape is constrained much more robustly than the absolute offset between the morning and evening spectra \citep[1-$\sigma$ uncertainty of $\sim$200 ppm in this case,][]{Holmberg2026placeholder}. To account for this, we allow for a second shift applied equally and oppositely for the two limbs (such that their sum is conserved) when comparing to models.

\section{Results} \label{sec:results}
We now turn to the results of these simulations. We first describe the temperatures and winds from the GCM modeling that are an input to \carma. We then turn to the 2-D-\carma\ cloud predictions and their effects on the transmission spectra. Next, we compare the variability of clouds in our \carma\ models to the observed spectral variability. Finally, we compare our 2-D models to 1-D \carma\ simulations to assess the influence of advection on our predictions.

\subsection{GCM temperature and wind structure}

\begin{figure}
    \includegraphics[width=3.35in]{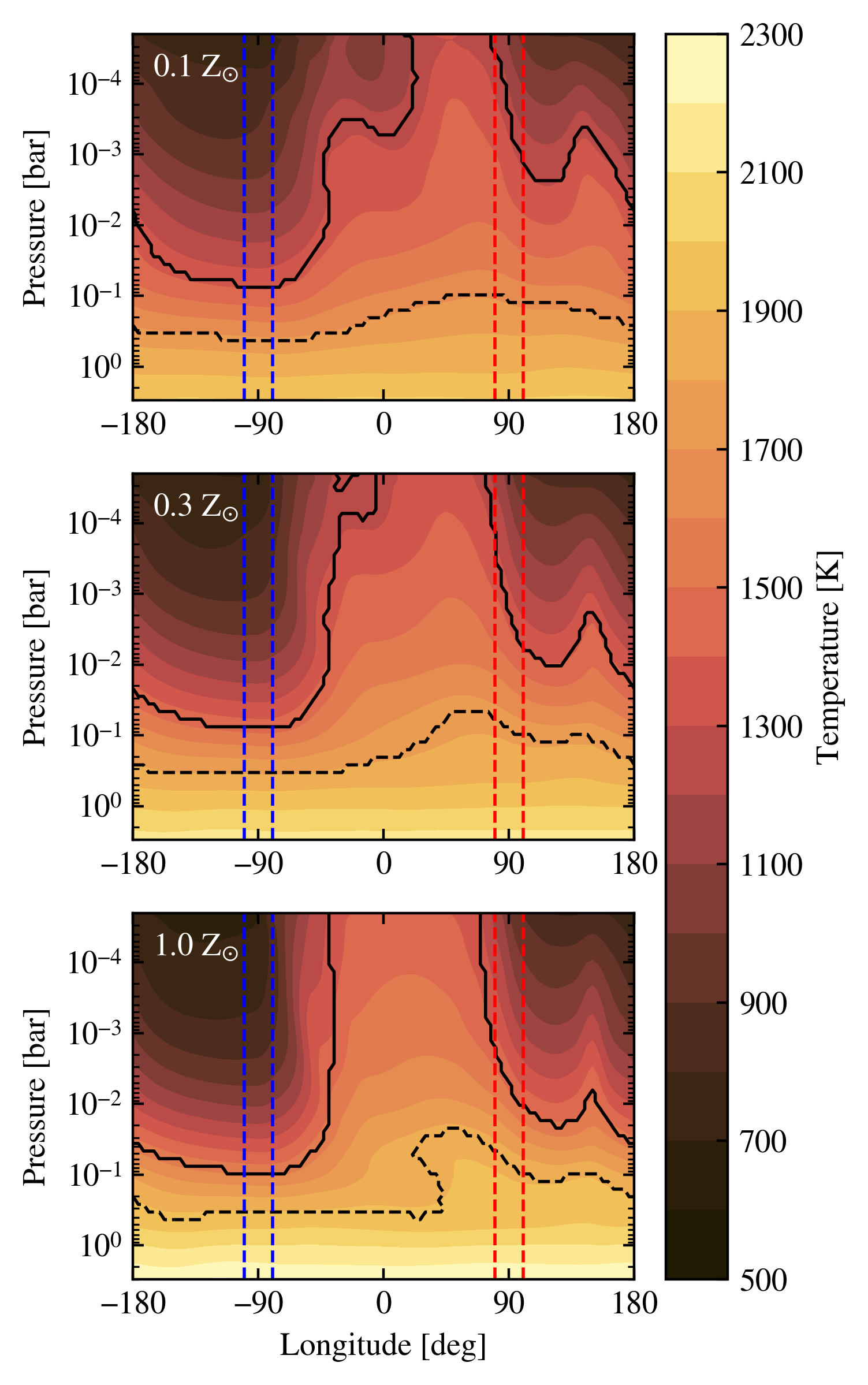}
    \caption{Pressure--longitude temperature structure inputs to the \carma\ simulations for each metallicity with the equatorial averaging described in text applied. The morning (blue) and evening (red) limbs are marked with vertical lines. The GCM included pressures down to 100 bar, but the domain was truncated to 3 bar (about 1 dex below the cloud base) for the \carma\ models. Note that the 0.3 Z$_{\odot}$ solar structure is interpolated from the other two cases and does not come directly from the GCM. The solid and dashed contours represent the intersection of the temperature structure and the \forst\ and \alo\ condensation curves from J. Weglarz et al., in preparation, respectively. The condensation curves are themselves metallicity-dependent, generated from a grid of models using a free energy minimization scheme with FastChem 4 \citep{Kitzmann2026}.}
    \label{fig:temperature}
\end{figure}

The two GCM results and the interpolated intermediate-metallicity model are displayed in Figure \ref{fig:temperature}, with the averaging and truncation applied to convert them to \carma\ inputs. The result is consistent with the canonical picture we have come to expect from hot Jupiter GCMs. The deep equator (below the photosphere and cloud base, $P\gtrsim0.3$ bar) is horizontally homogenized by dynamics, while at lower pressures the atmosphere bifurcates into a hot dayside and a cool nightside under stronger radiative forcing. A strong eastward jet offsets the hottest region of the atmosphere tens of degrees eastward of the substellar point (with the exact offset scaling with pressure). The nightside has an additional region of elevated temperature for $P\lesssim0.1$\ bar caused by convergent flow and consequent dynamical heating near the equator at those longitudes.\footnote{In a longitude-latitude map of the temperature, this is a chevron-shaped feature, as seen in many past hot Jupiter GCMs \citep[e.g.][]{Rauscher2010, Parmentier2013}.}

\begin{figure}
    \centering
    \includegraphics[width=3.35in]{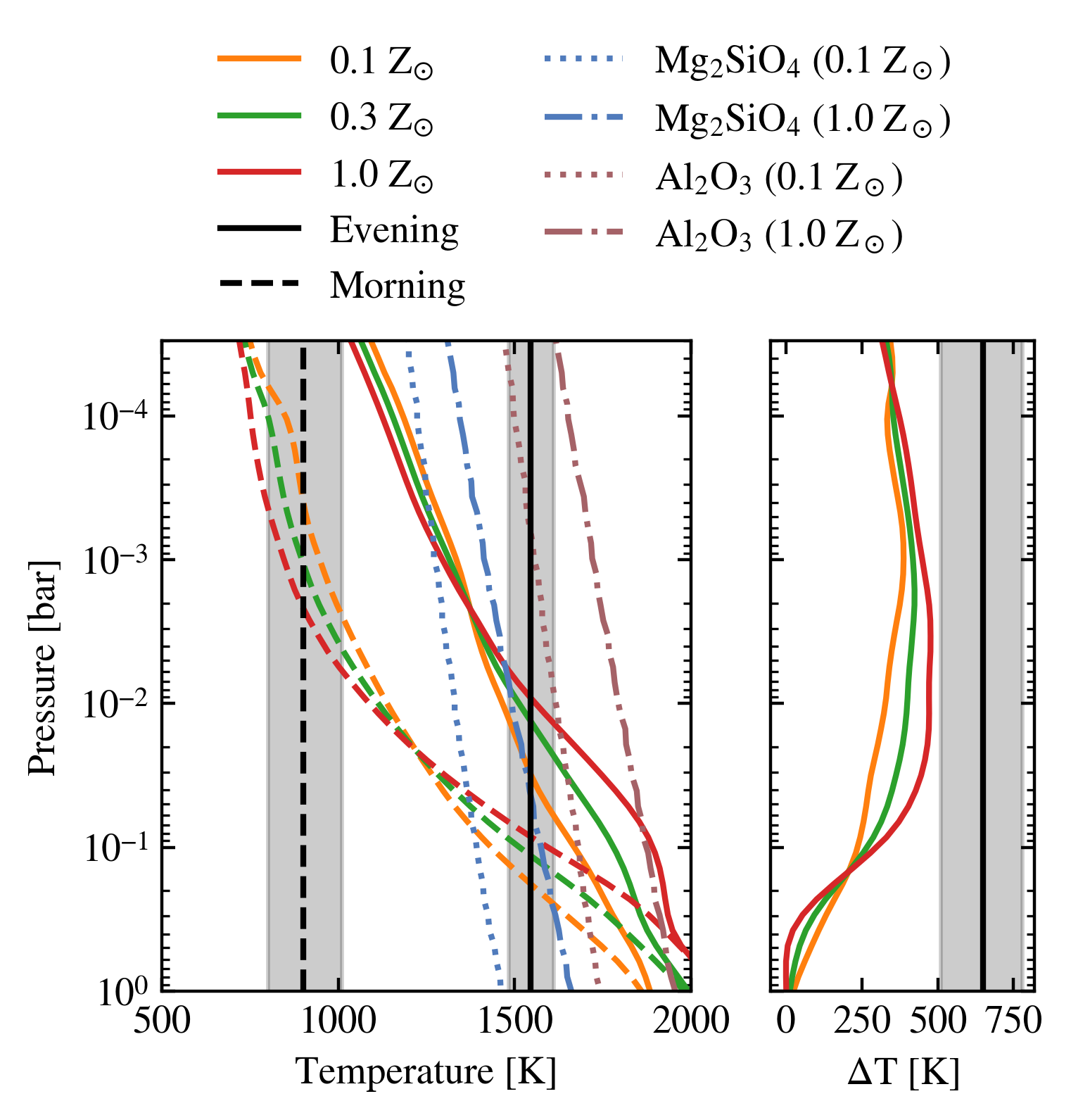}
    \caption{Left: Pressure-temperature profiles for the evening (solid) and morning (dashed) limbs from the GCMs, along with the retrieved 1 mbar evening and morning temperatures of \citetalias{Holmberg2026placeholder} (vertical lines, with 1-$\sigma$ confidence intervals shaded) and condensation curves for the dominant species in our analysis at 0.1 and 1.0 Z$_{\odot}$ (dash-dot and dotted lines). Right: Evening-morning temperature contrast, with positive values denoting a hotter evening limb. While the modeled and retrieved morning limb temperatures are comparable at 1 mbar, the evening temperatures are significantly hotter in the retrieval, driving the difference in the limb temperature contrast.}
    \label{fig:PTprofs}
\end{figure}

A complementary set of temperature-pressure profiles is displayed in Figure \ref{fig:PTprofs}. Under the influence of the eastward jet, our GCM models predict equatorial evening limbs 350--450 K hotter than morning ones at $P\sim10^{-3}$\ bar, with higher metallicity leading to a slightly larger temperature difference. This is less than what was inferred for this planet with JWST NIRSpec/PRISM by 1-2 $\sigma$ ($650_{-140}^{+130}$~K\footnote{Here we choose the 1 mbar temperatures from the three-point P-T parameterization of \citetalias{Holmberg2026placeholder} for quantitative comparisons, but note that the conclusions are insensitive to the chosen parameterization.}). This is not very surprising--- as stated in \citetalias{Holmberg2026placeholder}, the measured temperature difference is higher than expectations from GCMs, and is the largest measured difference to date across the population. The GCM morning limbs are 850-950 K at 1 mbar, consistent with the retrieved morning temperatures (T$_{\mathrm{1\,mbar},\,\mathrm{M}}=900_{-100}^{+110}$~K), but the model evening limbs are considerably cooler than the retrieved values ($\sim1300$ K in all cases at 1 mbar, compared to the retrieved T$_{\mathrm{1\,mbar},\,\mathrm{E}}=1546_{-63}^{+65}$~K). The evening limb temperatures are less uncertain that the limb-limb temperature contrast, putting the evening limb retrieval-model temperature discrepancy at the 3-4 $\sigma$ level. Notably, our GCM simulations do not include radiatively active clouds, which can change the temperature structure of the atmosphere \citep[e.g.][]{Lines2018models,Roman2019}. Given that the predicted clouds are mostly on the nightside, the qualitative impact of this feedback would likely be to heat the dayside and limbs by inhibiting nightside cooling \citep{Parmentier2021}, but assessing the quantitative impact would require further modeling.

For all three models, the eastward jet has an average speed of 3 -- 4.5 km/s, and it varies by less than 1 km/s with height above the cloud base. The jet strength depends weakly on the metallicity, with the 1 Z$_{\odot}$ case on average 0.8 km/s faster than the 0.1 Z$_{\odot}$ case. Following \citet{PowellZhang20242DCARMA}, we choose to pass the average zonal wind speed at the \tio\ cloud base to \carma. To assess the impact of this choice, we tried varying the wind speed in the \carma\ simulations by a factor of 2 in a few cases and found only small changes in the resulting transmission spectra.

Importantly, upper atmospheric temperatures\footnote{In this work, ``upper atmosphere'' refers to the region probed by transmission spectra. For Kepler-12b this is $P \lesssim 10$ mbar.} span cloud condensation curves for some species, most notably \forst\ (solid contour line in Figure \ref{fig:temperature}). Particularly in the low-metallicity case, the evening limb is very close to the condensation temperature, while the morning limb is much cooler and the dayside is much hotter. More refractory cloud species (most notably \alo), are predicted to zero-th order to be stable across the entire planet. We explore the impact of this more carefully with our 2-D-\carma\ models.

\subsection{2-D-\carma\ results: cloud distributions} \label{sec:distributions}
\begin{figure*}[h!]
    \centering
    \includegraphics[width=0.9\linewidth]{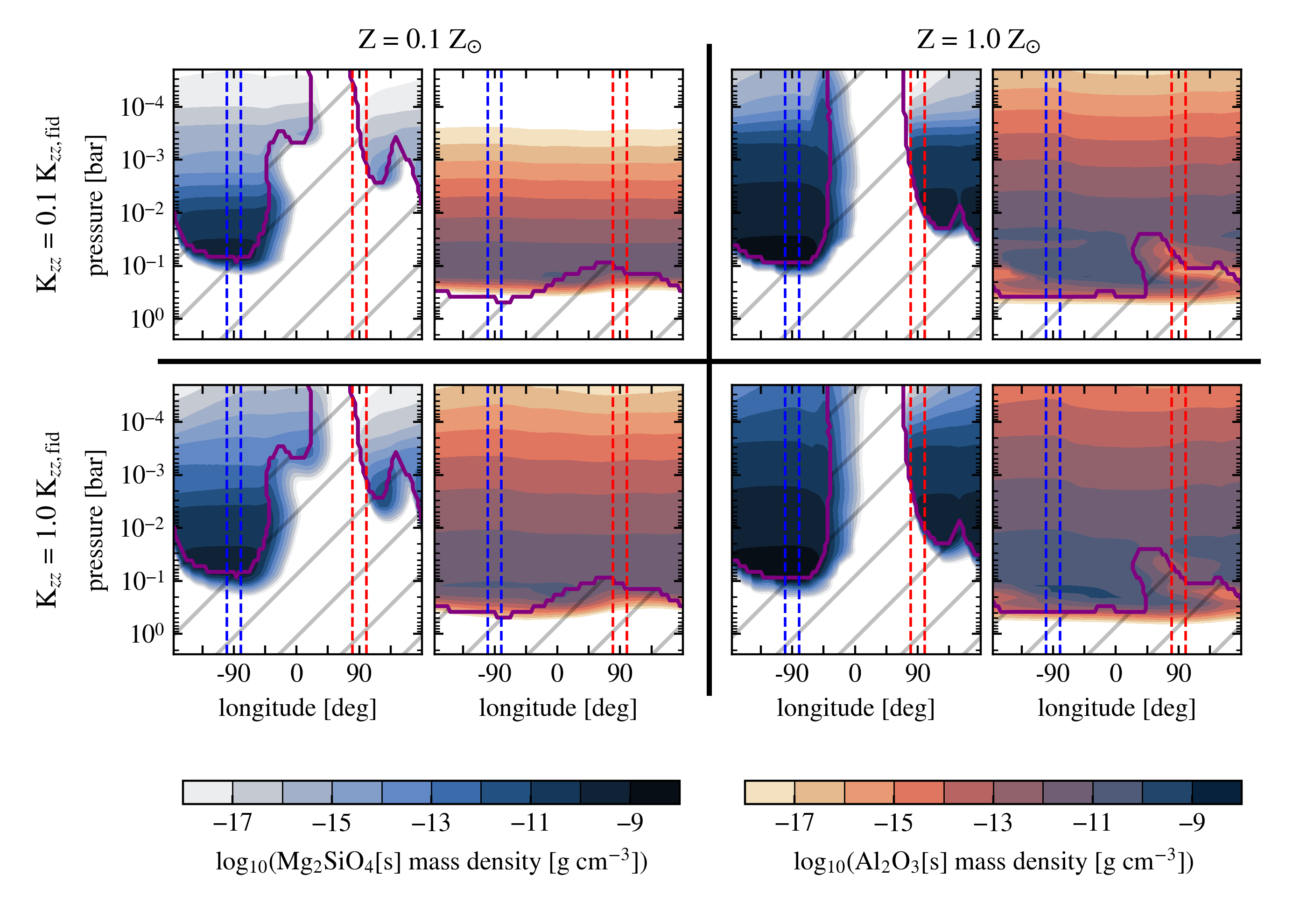}
    \vspace{-20pt}
    \caption{Condensed mass densities for the cloud species with the most impact on the transmission spectrum (\forst\ and \alo) for the end cases of our model grid. The purple line is the intersection of the condensation curve and the temperature structure. The hatched region is where the atmosphere is hotter than the condensation curve, and would be cloud-free in local equilibrium. Both cloud species are abundant on the morning limb (blue dashed line), regardless of mixing or metallicity assumptions. Vertical mixing controls the vertical extent of the cloud deck, without significantly modifying the horizontal distribution. \forst\ clouds disappear from the evening limb (red dashed line) at the lowest modeled metallicity, while some amount of \alo\ remains in the atmosphere at all longitudes, regardless of assumed mixing or metallicity.}
    \label{fig:grid_mdens}
\end{figure*}

We first focus on the distributions and properties of the cloud species that contribute most to the transmission spectrum in our models, \forst\ and \alo. We present an overview of the condensed mass densities predicted by 2-D-\carma\ for the end cases of our model grid in Figure \ref{fig:grid_mdens}, with equilibrium condensation curves overplotted. A similar figure for particle number densities can be found in Appendix \ref{sec:ndens}. To first approximation, condensed mass is present in some amount wherever clouds are thermodynamically stable, with a few exceptions. First, at sufficiently low pressures, vertical mixing is not strong enough to retain significant cloud mass in the upper atmosphere, regardless of thermodynamic conditions. Second, due to the pseudo-2-D nature of our models, some regions that would be cloud-free in equilibrium can retain clouds that formed in cooler conditions, and have not yet had time to evaporate after advection (i.e. to the east of the condensation contour within the hatched region). Likewise, some areas that would have clouds in local equilibrium but are just east of regions that are cloud-free do not have significant cloud coverage, because particles have limited time to form and grow before being advected out of them (we constrain the impact of this with 1-D models in Section \ref{sec:1D}). Of the two advective effects, the former is more noticeable, with some clouds extending up to tens of degrees eastward of their equilibrium limit, albeit at significantly lower mass density due to ongoing evaporation. The latter is more important for our analysis, however, since it impacts cloud coverage on the evening limb. This helps to clear the evening spectrum of silicates in some of our models (Section \ref{sec:spectra}, \ref{sec:1D}), but the quantitative extent of this is controlled by nucleation rates \citep[][]{Gao2020}, which are uncertain in the absence of lab measurements \citep[see, e.g.][]{Gao2021review}.

\begin{figure*}
    \centering
    \includegraphics[width=0.9\linewidth]{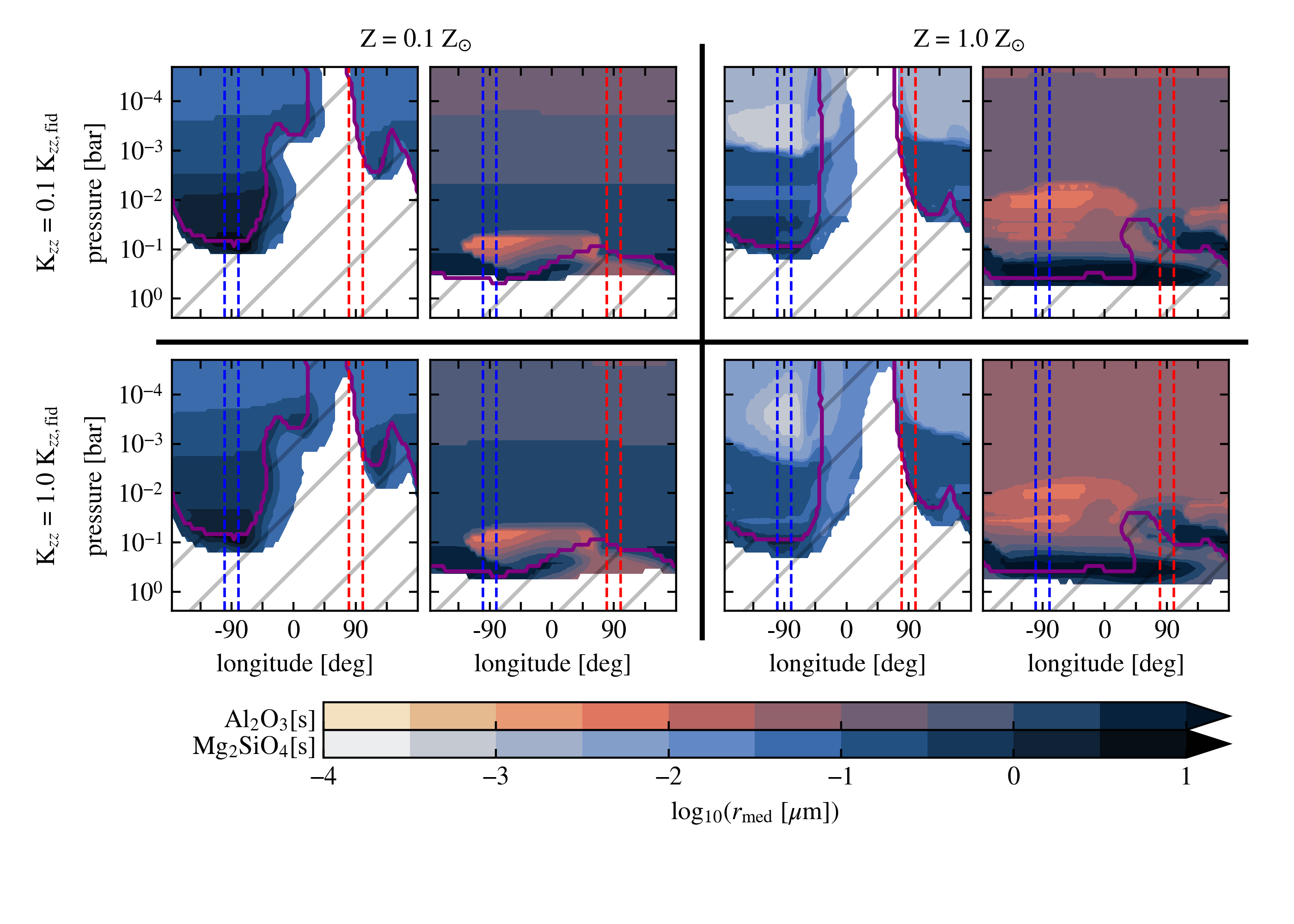}
    \vspace{-35pt}
    \caption{As in Figure \ref{fig:grid_mdens}, but with median particle radii in all locations where the condensed mass mixing ratio is within 12 dex of the maximum for each respective species. \forst\ particles are $\sim$30-100 nm in the transmission-probed region ($P<3$ mbar) in the low-metallicity models. At solar metallicity, particles are significantly smaller, especially for \forst\ (0.3-10 nm). \alo\ particles are horizontally homogenized, and comparatively larger at a given pressure. Mixing strength plays a role as well, producing larger particles when increased for \alo\ and low-Z \forst\ clouds, but has more complex impacts for solar-Z \forst.}
    \label{fig:medianradius}
\end{figure*}

When adjusting mixing strength and metallicity, we recover the qualitative trends we would expect. The stronger vertical mixing is, the more extended the cloud-deck is. Vertical mixing primarily impacts the region probed by transmission spectra via the total cloud mass in the upper atmosphere, but does not significantly change the longitudinal extent of the clouds in any case. Global cloud mass decreases with decreased metallicity as cloud-forming material is less abundant. Metallicity additionally has longitudinally inhomogenous effects, however. At lower metallicity, cloud-forming vapor is less saturated for a given pressure and temperature, and the condensation curve moves to lower temperatures, making the atmosphere overall less conducive to cloud formation. This is combined with the impact of lower metallicity on the temperature structure, which produces a significantly cooler deep atmosphere and a mildly cooler upper atmosphere\footnote{We note that the deep atmosphere conditions are set by the initial condition, which comes from PICASO 1-D RCE models.}. These two effects mostly cancel out for the majority of the atmosphere, with cloud bases landing at similar pressures and similar longitudinal distributions of cloud mass, with some exceptions. At lower metallicity, there is less \forst\ cloud mass on the evening limb, while the cloud deck extends significantly further onto the dayside from the morning limb in the upper atmosphere. By contrast, \alo\ remains thermodynamically stable for all longitudes at P $\lesssim10^{-2}$ bar, regardless of metallicity, and so only has subtle variations in density with longitude in the upper atmosphere.

Particles exhibit a variety of size distributions in the region probed by transmission spectroscopy based on varied parameters. We show the median particle sizes in Figure \ref{fig:medianradius} for \forst\ and \alo. At subsolar metallicity, \forst\ particles have median radii of $\lesssim$0.1 $\mu$m on the evening limb and 0.1-0.5 $\mu$m on the morning limb, where particles have had more time to grow. Particle sizes are mostly insensitive to mixing strength for \forst, for which particle growth is limited by the advection time rather than the settling timescale due to dayside evaporation. \alo\ particles are homogenized across the two limbs by the combination of advection and uninterrupted formation conditions, with median particle sizes of 0.1-0.5 $\mu$m, with slightly larger particle sizes in stronger-mixing cases. At solar metallicity, \forst\ particles are significantly smaller on both limbs (0.3-10 nm). \alo\ particles are also smaller than in the subsolar cases, albeit to a lesser extent (10-100 nm, with a roughly linear dependence on mixing strength).

These changes in upper-atmosphere particle size with metallicity for both species can be attributed to the abundance of the \tio\ seeds on which they form. In the sub-solar metallicity cases, \tio\ number density peaks at $\sim 3\times10^{-2}$ bar, and monotonically decreases at lower pressures. In the solar-metallicity cases, however, the \tio\ number density is doubly-peaked. This is driven by significant \tio\ evaporation across the dayside persisting at lower pressures in the solar-metallicity case. Evaporation is insignificant in the low-metallicity case for all $P<10^{-2}$ bar due to the lower atmospheric temperatures. By contrast, the solar metallicity case has isolated regions of significant \tio\ evaporation in the hottest dayside regions, localized in both longitude and pressure, all the way up to $3\times10^{-4}$ bar. This has the net effect of shrinking the upper-atmosphere \tio\ particles as TiO$_2$ is returned to the gas once per advection time, subsequently nucleates near the evening limb, and enables high nucleation rates for \forst\ and \alo\ across the nightside and morning limb. We note that this TiO$_2$ sublimation is in tension with our omission of gas-phase TiO from the GCM radiative transfer. While this dayside sublimation does not occur in our best-fitting (e.g. most metal-poor) models, it does call into question the framework of using TiO$_2$ seeds in the upper atmosphere for planets like this one where profiles lie near the TiO$_2$ condensation curve. We discuss this further in Section \ref{sec:tiodiscussion}.

\subsection{2-D-\carma\ results: comparison to JWST NIRSpec/PRISM transmission spectra}\label{sec:spectra}
\begin{figure*}
    \centering
    \includegraphics[width=7in]{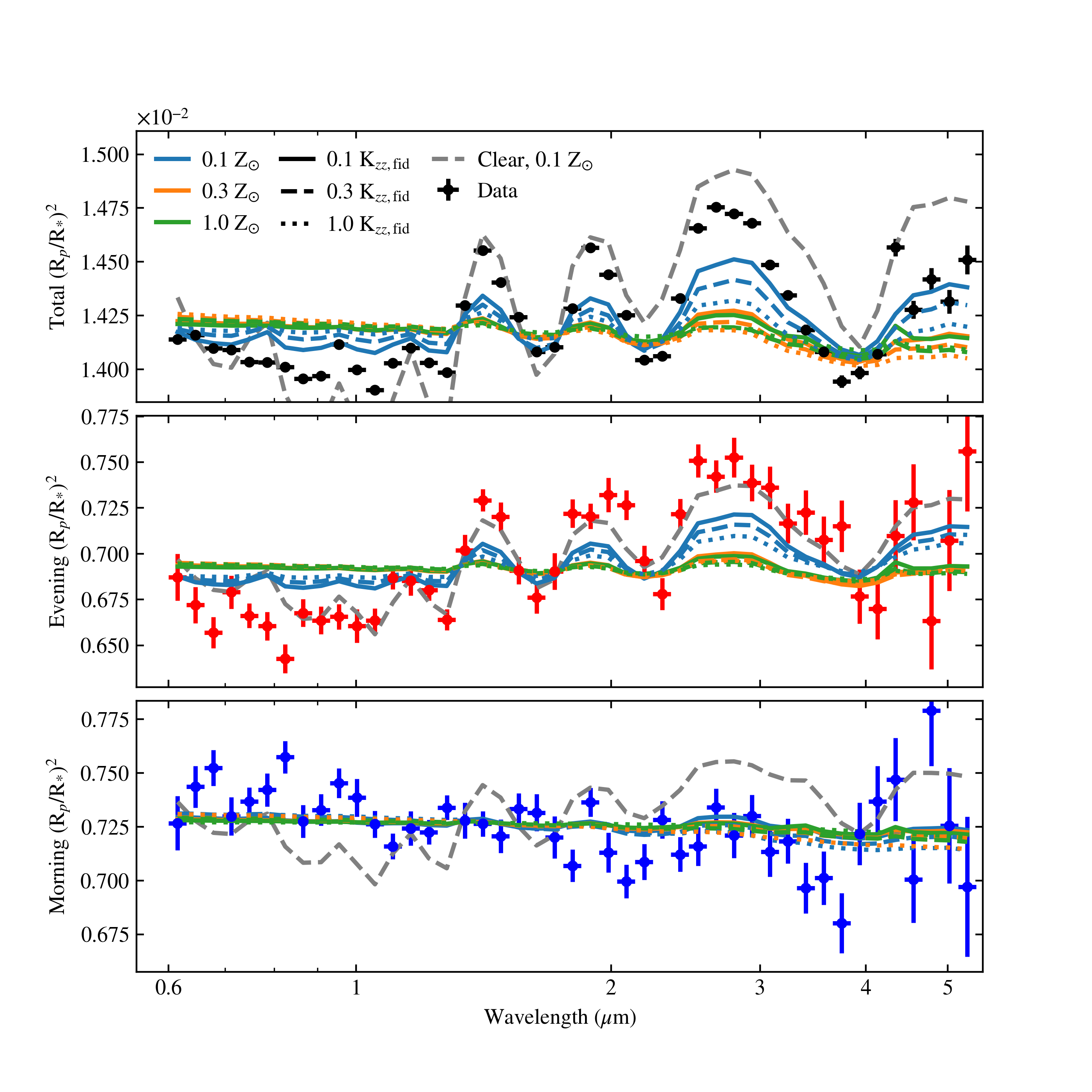}
    \vspace{-30pt}
    \caption{Model spectra from each of the 2-D-\carma\ runs, with opacity from all cloud species included, compared to the full-disk, evening limb, and morning limb spectra from \citetalias{Holmberg2026placeholder} binned to R=20. The 0.1 Z$_{\odot}$ clear spectrum (gray line) is included to indicate the amplitude of molecular features in the cloud-free baseline, which are qualitatively consistent at all metallicities. 
    While the evening limb data are basically consistent with our clear model, the morning limb clearly requires clouds. All cloudy models that include \alo\ (colored lines) have significantly smaller spectral features than the data, however, pointing to an overabundance of predicted clouds on the evening limb. Models of different metallicities exhibit differing degrees of this problem, but none compare favorably with the data.}
    \label{fig:allspecspectra}
\end{figure*}

\begin{figure*}
    \centering
    \includegraphics[width=7in]{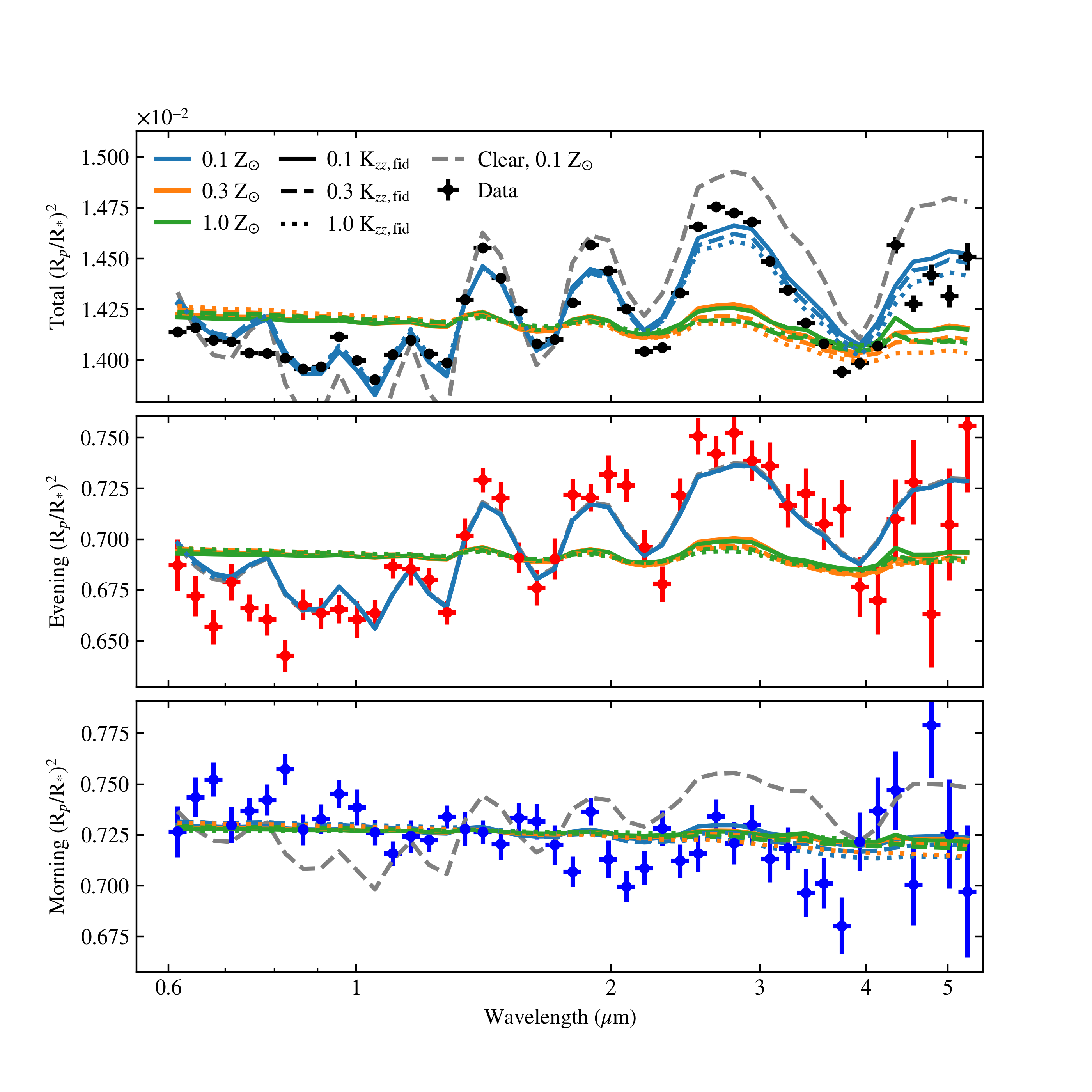}
    \vspace{-30pt}
    \caption{The same as Figure \ref{fig:allspecspectra}, but with opacity from \alo\ excluded. With clouds now dominated by asymmetric \forst\ opacity, some models can roughly reproduce the full-disk feature amplitude, the deep features of the evening limb, and the strong muting of the morning limb. This is particularly true of the 0.1 Z$_\odot$\ cases, matching the best-fit metallicity of \citetalias{Holmberg2026placeholder}. We note that in all cases the morning limb (and therefore the full-disk spectrum) is still too muted. Despite being essentially clear (compare blue and gray lines), the evening limb spectra also slightly underestimate feature amplitudes in our best-matching models.}
    \label{fig:noAlspectra}
\end{figure*}

We now turn to comparing the modeled transmission spectra to observations. With three thermal structures, nine associated \carma\ runs, and the assumption of solar abundance ratios, we do not expect to match the JWST spectra perfectly, but rather aim to recover the most salient features of the asymmetric limbs: the cloud-free evening limb, the cloudy morning limb, and the approximate amplitude of the gas features. For all spectral comparisons, we allow an offset to the model spectrum to fit the full-disk spectrum, allowing for error in the reference pressure and radius, then allow the morning and evening spectra to move up and down in a way that conserves the same net offset as the full-disk spectrum, accounting for the strong negative covariance between the offsets of the individual limbs in the data. The data in Figures \ref{fig:allspecspectra} \& \ref{fig:noAlspectra} are the average spectra combining both JWST transits \citepalias{Holmberg2026placeholder}.

We compare each of the \carma\ runs with all species included to the disk-integrated spectrum and the spectra of each limb in Figure \ref{fig:allspecspectra}. The spectra from models with all species included share the same first-order problem, regardless of metallicity or mixing--- the influence of clouds is far too large when compared to the data, especially on the evening limb, which is consistent with being entirely cloud-free (both in our analysis and by the retrievals of \citetalias{Holmberg2026placeholder}). This is primarily due to the opacity of \alo, which is thermodynamically stable at all longitudes in the upper atmosphere and is therefore present on both limbs. Despite being a relatively minor constituent in the upper atmosphere compared to \forst\ when both are present, \alo\ still contributes significantly to the optical depth in transmission when \forst\ is absent, as the second-most prominent condensate.

\begin{figure}
    \includegraphics[width=\columnwidth]{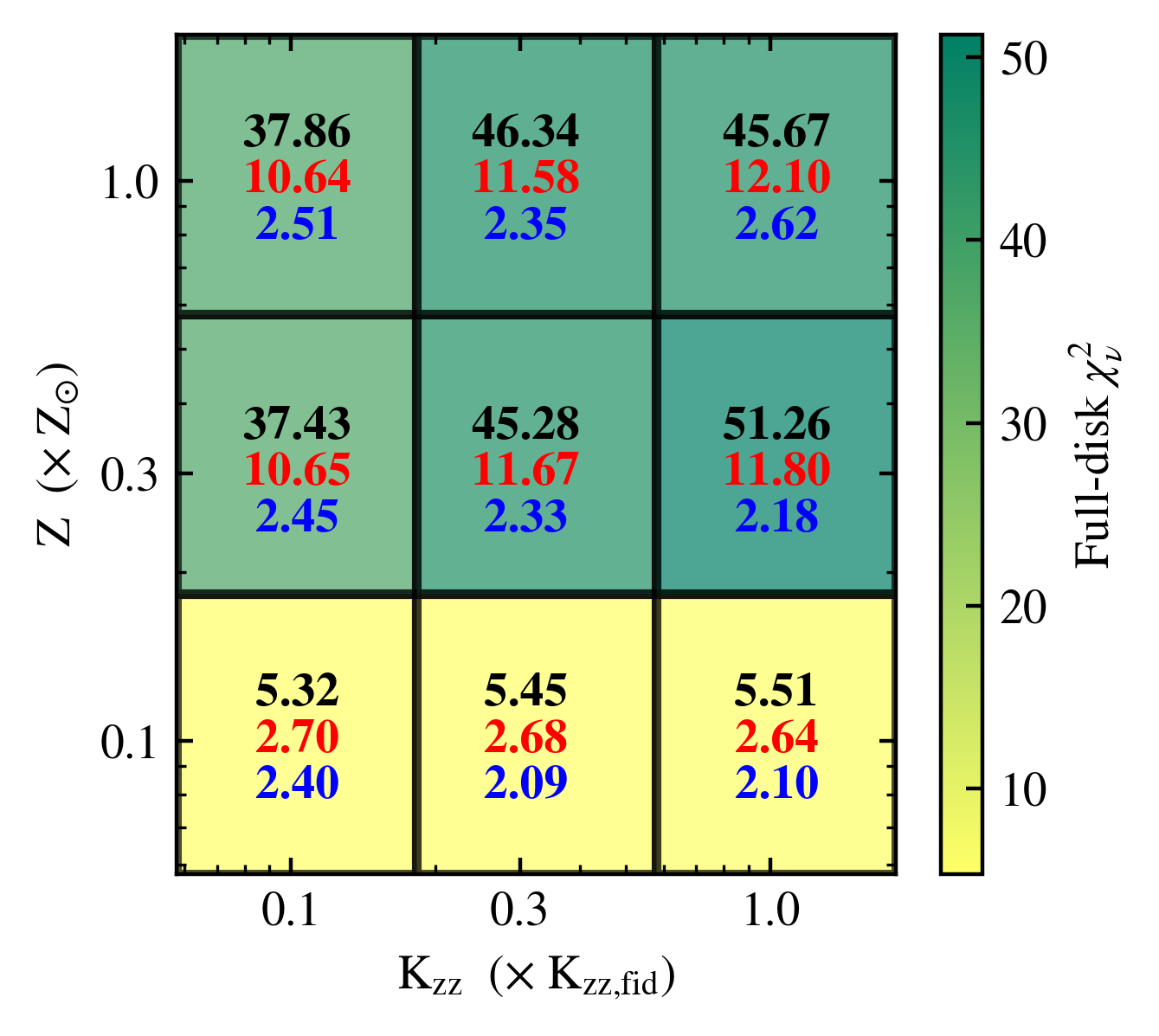}
    \caption{$\chi_\nu^2$ values for each model spectrum presented in Figure \ref{fig:noAlspectra} (without \alo\ opacity) evaluated against the full-disk (black), evening (red), and morning (blue) spectra binned to R=20. The background color is scaled by the full-disk $\chi_\nu^2$. Our 0.1 Z$_\odot$ models can all explain the data roughly equally well, while all other models are strongly disfavored due to a too-cloudy evening limb.}
    \label{fig:chi2}
\end{figure}

In Figure \ref{fig:noAlspectra}, we show the same comparison, but artificially exclude opacity from \alo. These condensates share \tio\ nucleation sites, so in principle excluding one should impact the abundance of the other. In practice, \alo\ number densities are much lower than \forst\ ones, so omitting \alo\ opacity without re-running the models is well-justified (see Appendix \ref{sec:ndens}). Interestingly, when we make this choice, we are able to reproduce the broad characteristics of the data in our low-metallicity cases. Cloud opacity is dominated by \forst\ in this case, which disappears from the evening limb at sufficiently low metallicity (Figure \ref{fig:grid_mdens}). In these cases, we are able to match the amplitude of the full-disk features and the strong asymmetry between the deep features of the evening limb and the shallow ones of the morning limb. Our best-matching models still over-damp the morning features, and do not recover the overall spectral slope of the data. We present $\chi_\nu^2$ values for each of these spectra in Figure \ref{fig:chi2}, and conclude that all of our low metallicity models can explain the dataset equally well, as long as \alo\ is excluded. These $\chi_\nu^2$ values presented were evaluated on the data binned to R=20, the plotted resolution, fitting 1 free offset for the full-disk spectrum and 2 for the limbs to 45 spectral points for 44 and 43 degrees of freedom, respectively. $\chi_\nu^2$ values decrease somewhat at higher spectral resolution, but the model comparison story is unchanged. We note that none of these spectra are good statistical matches to the disk-averaged data, driven primarily by underestimation of the water feature amplitudes on both limbs, but that is expected due to the coarseness of our model grid, strong assumptions of elemental abundances, and the precision of the data. We also evaluated full covariant likelihoods for the cloudy models following \citetalias{Holmberg2026placeholder} in lieu of fitting a shift of each limb and found essentially the same conclusion--- there is no statistical preference between the three low-Z models, but they are decisively favored ($\log_{10}(\Delta \mathcal{Z}) > 100$) over the 0.3 Z$_\odot$ and 1.0 Z$_{\odot}$ models.

\subsection{Comparing variability in models and data} \label{sec:variability}
The analysis of \citetalias{Holmberg2026placeholder} measured statistically significant changes between two transmission spectra taken five months ($1.3\times10^{7}$\ s) apart, at the 50 ppm level. Their retrieval framework could account for this variability with small changes in cloud coverage on the morning limb or possible stellar variability. \carma\ models often have time-dependent cloud distributions, with previous work finding variation in cloud properties driven by a variety of processes, including coagulation (which we do not model here) on Venus \citep{Gao2014Venus} and a process analogous to the rain cycle on GJ 1214b \citep{Gao2018GJ}. It is in general difficult to diagnose how much to trust the amplitudes and timescales of this variability even when the model mechanism is fully understood, however, due to the simplified treatment of mixing and dynamics within the model \citep{Gao2018GJ}. Nevertheless, here we evaluate the level of variability in our \carma\ models to evaluate both the feasibility of cloud-driven variation and the sensitivity of our results to the model runtime. To do this, we continued each model run (from the $4\times10^{10}$\ s snapshot shown in Figures \ref{fig:grid_mdens}-\ref{fig:noAlspectra}) for four additional intervals each of $10^7$, $10^8$, $10^9$ s, for a total of twelve more samples per model. These 2-D \carma\ models predict negligible spectral variability, with roughly ppm-level consistency between spectra at all time samples. If the observed variability is cloud-driven, our model is not capturing the mechanism (e.g. through neglected radiative feedback, fully 3-D transport, variability in thermal structure, or combinations thereof). This additionally shows that our results are insensitive to model runtime.

\subsection{Comparison of 1-D and 2-D \carma\ models} \label{sec:1D}
\begin{figure*}
    \includegraphics[width=\textwidth]{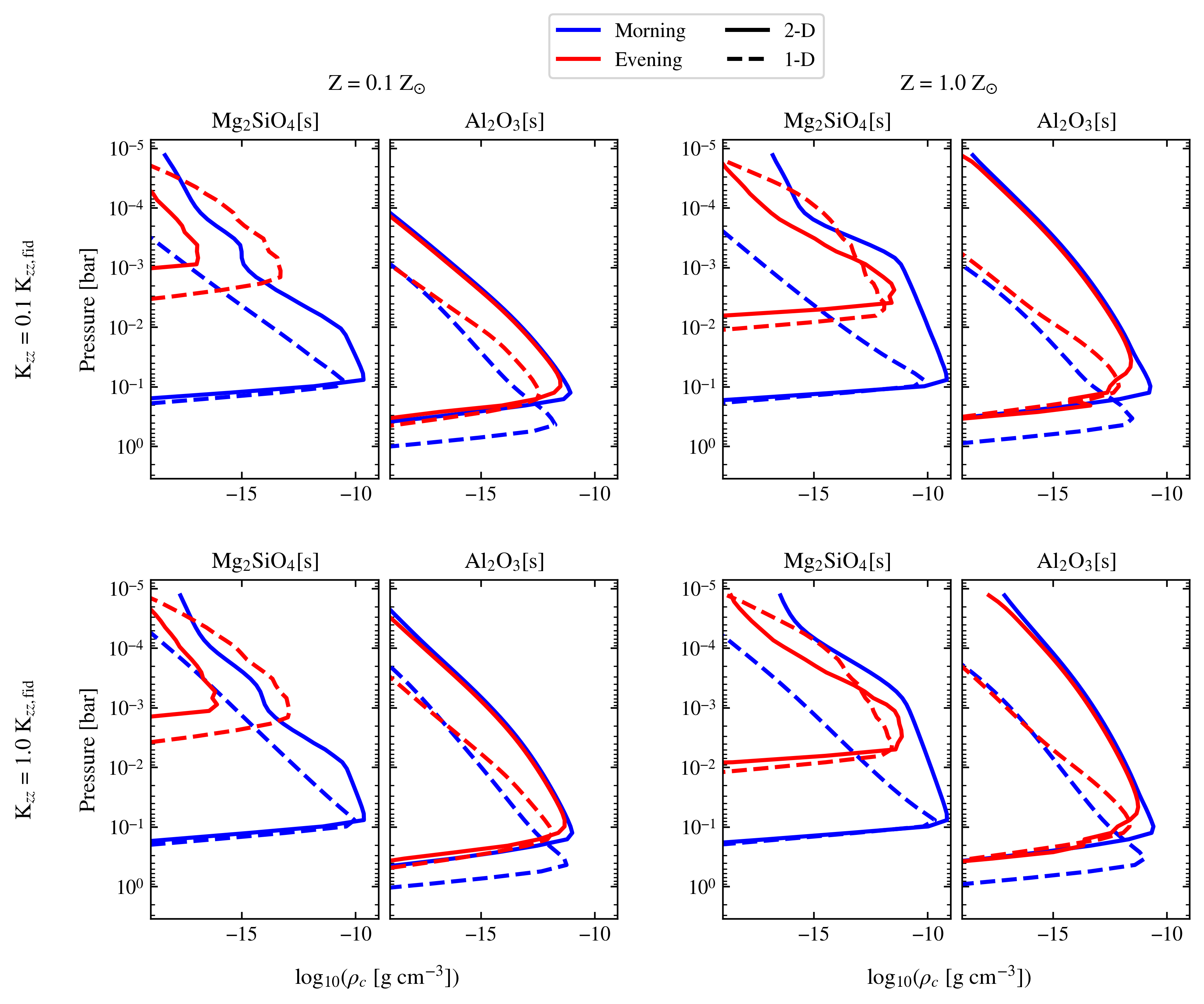}
    \caption{Comparison of limb cloud mass profiles from our 1-D and 2-D models for \alo\ and \forst\ for the end cases of our model grid. Relative to 2-D, 1-D models uniformly under-predict \alo\ abundance in the upper atmosphere. \forst\ has more complex differences (see text), but 1-D models predict its presence at all evening limbs, while 2-D predict it to be absent in the low-metallicity evening limbs.}
    \label{fig:1Dv2D}
\end{figure*}

Given that most of the microphysical modeling in the literature is 1-D, we now compare to corresponding 1-D models to contextualize our 2-D results. We compare the cloud mass profiles from our 2-D models to corresponding 1-D models in Figure \ref{fig:1Dv2D}, averaged within 10$^\circ$ of the limbs. There are three main differences between the 2-D and 1-D results. 

First, 2-D models generally produce cloud decks that are more vertically extended and have significantly more total condensed mass. We attribute this to the same mechanism identified by \cite{PowellZhang20242DCARMA} for global cloud mass: advection moves small particles from efficiently nucleating regions to regions of efficient condensation. This allows a given atmospheric layer to form clouds very efficiently, leveraging both the most favorable nucleation and most favorable growth sites. This effect dominates on all morning limbs and for \alo\ particles in all cases. 

The evening limbs, in contrast, have significantly less condensed \forst\ mass in 2-D. This is a straightforward consequence of advection; clouds on the evening limb are constantly advected away and replenished with cloud-free gas from the hot dayside, resulting in fewer clouds being present. Without the same depletion mechanism, 1-D clouds can exist statically as soon as they are thermodynamically favored (right at the evening limb, see the left panels of Figure \ref{fig:temperature}). This different behavior is only seen for \forst\ because it evaporates across the dayside, while \alo\ does not. This has a larger impact at low metallicity due to cloud formation becoming thermodynamically favorable closer to the limb (i.e. condensation starts closer to the limb for sub-solar metallicities, see Figure \ref{fig:temperature}). 

A final qualitative difference between the 1-D and 2-D models is the relative cloud mass between the limbs at low pressures ($P < 10^{-2}$\ bar). In 1-D, the evening limb has more condensed mass than the morning limb at low pressures, in strong contrast to the 2-D models. This is driven by the heights of the respective limb cloud bases \cite[see][]{Powell2019}. In the 1-D models, transport of condensible gas is treated separately on the two limbs, and each has a separate deep reservoir to draw from. This results in the morning limb, with a significantly deeper cloud base, having less gas available to condense at the lower pressures where cloud formation becomes favorable on the evening limb, and therefore less upper-atmosphere cloud mass. This is despite the column-integrated mass being much larger on the morning limb. In contrast, the 2-D treatment, by coupling the two gas reservoirs through advection, diminishes this difference and produces more comparable upper-atmosphere cloud masses, all other things being equal.

These factors combine to qualitatively change the conclusions we would draw based on comparisons to 1-D vs. 2-D models. In particular, none of the 1-D models reproduce the clear evening limb, regardless of the inclusion of \alo. In general, the 1-D models over-mute the evening spectrum and under-mute the morning spectrum. This leads to some cancellation in the full-disk spectra, where $\chi_\nu^2$ values are competitive with the 2-D models, but the individual limb fits are significantly worse (no 1-D model has $\chi_\nu^2 <4$ for both limbs). This emphasizes both the importance of dynamics in setting cloud distributions in hot Jupiter atmospheres and the extra information content of limb-resolved analyses.

\section{Discussion} \label{sec:discussion}
By combining a 3-D GCM and a pseudo-2-D microphysical model, we have shown that the significant cloud limb asymmetry in the transmission spectrum of Kepler-12b can be naturally explained by \forst\ clouds. As long as we omit opacity from \alo, our low-metallicity models (dominated by \forst\ clouds) can qualitatively match the overall gas feature depth, the strongly muted morning limb, and the cloud-free evening limb measured by \citetalias{Holmberg2026placeholder}. Here, we discuss the quality of the spectral match we achieve and remaining differences, point to possible mechanisms for \alo\ depletion, and point to some model limitations.

\subsection{Quality of model--data match}
While we can account for the strong asymmetry of the limb clouds to first order if \forst\ is the dominant condensate in the upper atmosphere, a number of differences remain between both the inferred temperature structure and the spectra. First, our models slightly undershoot the amplitude of features in our best-fitting evening spectrum (which is essentially clear for the purposes of the transmission spectrum). This is qualitatively in line with the retrieved evening limb temperature of \citetalias{Holmberg2026placeholder} being $\sim250$\ K hotter than the evening limb in our 3-D simulation. It is not immediately clear how this can be resolved from the model side. The GCM models are drag-free, maximizing the strength of the jet. This likely maximizes the limb temperature contrast as well for the radiative forcing we employ, as drag would decrease the hotspot offset and cool the evening limb \citep[see, e.g., the dragged and drag-free GCMs of][]{Roth2024}. A known omission in the GCM simulations is radiative feedback from clouds, which could raise dayside temperatures with a nightside greenhouse effect, potentially bringing the modeled evening limb closer to the data constraint, but the level of the impact is not clear without further modeling. If the evening limb is 250 K hotter than the model predicts, then the lack of silicate clouds is trivial to explain regardless of metallicity or mixing, as the evening limb in all models is within 100 K of the sublimation temperature.

Second, our models agree with the retrievals of \citetalias{Holmberg2026placeholder} in that they point to a population of sub-micron particles on the morning limb, but our models over-damp some of the gas-phase features, pointing to an overabundance of clouds in our model, and miss the spectral slope, possibly indicating that our \carma\ models produce too many large particles. Finally, our model spectra have a K absorption feature at 0.8$\mu$m that is not present in the data. This is probably not a consequence of our predicted clouds, but rather a low abundance of neutral K, as inferred by the free retrievals of \citetalias{Holmberg2026placeholder}. We do not include the condensation of any K-bearing clouds (e.g. KCl) in our \carma\ models, but K depletion by condensation is unlikely as our GCM temperature structures are too hot for KCl condensation at any location. Overall, we find the level of agreement between the forward models and data and the fact that the match is sensitive to the atmospheric metallicity encouraging, especially given that the metallicity dependence points to a similar composition to that inferred by the retrievals. We note that in the special case of planets like Kepler-12b, with stark cloud limb asymmetry, clouds on the morning limb presumably formed in a single advection time (as they do in our \carma\ models). This makes remaining mismatches between data and model predictions particularly informative on the earliest stages of cloud formation, where microphysical uncertainties are greatest \citep[see, e.g.][]{Gao2021review}. As more limb-resolved measurements become available for planets like this one and trends emerge, their constraining power on microphysical models will increase dramatically.

\subsection{Accounting for \alo\ depletion}
In order to get a qualitative match to the spectrum, we need to omit opacity from \alo\ (Figures \ref{fig:allspecspectra} and \ref{fig:noAlspectra}), a problem that persists regardless of the explored mixing strengths. We are not the first to find a better fit to data when omitting certain cloud species from a microphysics code. \cite{Carone2026} find a significant improvement in model-data match for WASP-39b with another microphysical model when omitting opacity from Fe-bearing cloud species. However, to the best of our knowledge, we are the first to encounter this problem with \alo\ specifically. We propose a few physical mechanisms that might reconcile this tension.

First, there is the possibility that our explored parameter range is not wide enough to capture cold-trapping, which preferentially removes more refractory grains from observed layers. If $\kzz$ were lower than explored in this work, the \alo\ cloud deck would become more compact, potentially removing it from the atmospheric level probed by the transmission spectrum. Because the cloud base is deeper for \alo\ than \forst, it is plausible that \forst\ could remain in the upper atmosphere while \alo\ would not. We chose not to explore lower values due to increasing convergence time requirements with decreasing $\kzz$. Already, at a tenth of our fiducial mixing, convergence is limited by the mixing time from the cloud base to the top of the atmosphere ($\sim10^{10}$ s). Similarly, our GCM models assume a deep boundary condition of T$_{\rm{int}}=590$ K. This value was chosen based on the work of \citet{Thorngren2019Tint}, and given Kepler-12b's inflated radius, it seems likely that a high internal temperature such as this is appropriate. If the deep atmosphere were cooler, the \alo\ cloud base would move to higher pressures, potentially leading to more efficient cold-trapping of \alo\ and a clearer evening limb. This is in line with the argument of \citet{Parmentier2016} that more refractory cloud species sequentially disappearing from the atmosphere as equilibrium temperatures decrease (e.g. via cold-trapping) naturally explains the persistence of asymmetric reflection in \textit{Kepler} phase curves. In a similar vein, \citet{Fu2025} suggested that existing population-level transit limb asymmetries are well-explained by a model where silicates settle out and are replaced by more volatile clouds in cooler planets. Additional limb asymmetry measurements across equilibrium temperature will help to more firmly establish the role of cold-trapping in these atmospheres.

Alternatively, there could be issues with our assumed material physics. Our \carma\ models use Young's relation \citep{Pruppacher2010} to set the contact angle between \alo\ and \tio, but assume the interfacial energy between \alo\ and \tio\ interface is 0 in the absence of laboratory measurements. This choice produces an lower limit on the contact angle and therefore an upper limit of the efficiency of nucleation. If the surface energy of \alo\ itself were different than our assumed value, this would also change the contact angle. If we assume a larger contact angle, fewer \alo\ particles nucleate in the atmosphere. The condensed mass is therefore be pushed into fewer, larger particles, which contribute less total optical depth and are more prone to gravitational settling. This leads to a more vertically compact cloud deck, and helps to reconcile our models with observations, but only if the contact angle is significantly increased ($\gtrsim80^{\circ}$, compared to the fiducial $44^{\circ}$, see Appendix \ref{sec:contactangle}). Additionally, quantum-chemical simulations have shown that production of Al$_2$O$_3$ may itself be a bottleneck to its condensation, which is not considered here \citep{Gobrecht2022}. If errors in microphysical parameters present the solution, overestimation of \alo\ opacity with \carma\ will eventually emerge as a persistent problem for hot Jupiter atmospheres, since it would be based on the fundamental material physics rather than anything specific to Kepler-12b. We additionally tested whether varying the intrinsic elemental abundance of Al can produce a better match, but at least within a factor of 10 of our fiducial assumptions, it cannot (Appendix \ref{sec:contactangle}).

Finally, another potential solution lies in disequilibrium thermodynamics. In tenuous upper atmospheres ($<10$ mbar), the collision rates that equilibrate gas and cloud temperatures drop off, and particles and gas thermally decouple \citep{Lavvas2017, Lavvas2021}. \cite{Shefferson-Nagata2026} recently demonstrated that this can impact the presence of different types of aerosols differently. Particles that absorb starlight more efficiently than they can re-emit (like \alo, but not \forst) may overheat themselves until they sublimate, limiting their presence. This offers a potential mechanism to preferentially remove \alo\ without impacting \forst, but without further calculations it is difficult to tell if it would be enough to resolve the model-data tension in this case.

Both \forst\ (and other silicates) and \alo\ have distinct absorption features in the mid-IR \citep[both at $\sim10\mu$m but with different shapes, e.g.][]{Wakeford2015}. With MIRI spectra, species can be identified, providing more definitive constraints on which species are present in the upper atmosphere \citep{Grant2023, Inglis2024, Dyrek2024, Chubb2026}. We extend our best-fitting spectra to the MIRI range in Appendix \ref{sec:MIRI}. Upcoming MIRI observations of Kepler-12b (GO program 7849, PIs: S. Moran, L. Alderson) will provide an additional lever with which to constrain cloud properties and the physics of cloud formation in this atmosphere. Additionally, while none is currently scheduled, a dayside emission spectrum or thermal phase curve of this planet would be constraining on the question of \alo\ condensation, as it is the only significant condensate our models predict on the eastern dayside, and emission probes deeper pressures where we posit \alo\ clouds may be confined.

A similarly clear evening and cloudy morning has also been observed for WASP-94Ab, a planet with similar equilibrium temperature, mass, and radius to Kepler-12b, but a solar-to-supersolar retrieved metallicity and more modest retrieved limb temperature contrast \citep{Mukherjee2026}. A comparative analysis between these two planets could help to determine whether \carma's over-prediction of \alo\ opacity is a generic result, or a unique trait of Kepler-12b.

\subsection{Limitations of our modeling}
It is worth emphasizing that the 2-D modeling presented here, by necessity, only models the region dominated by the jet (within 20$^\circ$ of the equator) and only consider zonal flows. We then assume that the output is representative of every profile along the respective terminator when calculating the spectra. Fully 3-D tracer-based cloud treatments have shown that more physically complex transport can produce latitudinally banded cloud structures, in some models concentrating clouds toward the poles \citep[][]{Mehta2026, Lines2018models, Parmentier2013} and in others enhancing equatorial cloud coverage \citep{Lee2016clouds}. Our treatment, with equator-only zonal transport and diffusive vertical mixing, does not account for these latitudinal variations, potentially limiting the accuracy of our model.

Additionally, we generate spectra assuming that the limb profile of the \carma\ model, averaged within 10$^\circ$ of the limb, is representative of every profile contributing to the spectrum. While we have tested that our results are not sensitive to the exact longitudinal extent of the average between 5$^\circ$ and 15$^\circ$, our approach does not take into account the detailed impact of changes in cloud abundance and temperature variations along the line of sight. This could bias our spectra in a handful of ways. First, assuming equatorial profiles are the only ones that contribute to the spectrum likely over-estimates the limb-averaged scale height as the equator is hotter than the poles, and additionally could over-estimate cloud coverage at the morning limb, where it is enhanced in our models by transport characterized by the equator. Second, by neglecting changes in temperature along the transit chord, we may under-weight contributions from hotter longitudes with larger scale heights, which would act in the opposite direction to the equator-only bias. More detailed multi-dimensional post processing would alleviate these issues and could potentially obtain a better the spectral match on the evening limb, but would not impact our overall qualitative conclusions regarding the cloud coverage differences between the limbs.

\subsubsection{No gaseous TiO, but \tio\ sublimation?} \label{sec:tiodiscussion}

In our GCMs, we omit gas-phase opacity from TiO based on the large body of observational evidence that the thermal inversions produced by TiO in model atmospheres are not present in nature in this temperature regime \citep{Baxter2020inversions, Mansfield2021, Roth2024}, despite the fact that in well-mixed chemical equilibrium we would expect TiO to be present \citep{Hubeny2003, Fortney2008}. This absence is typically attributed to cold-trapping, wherein Ti-bearing molecules condense and settle in the deep atmosphere and gaseous Ti is therefore absent in the observable layers. Our models, which model condensation of \tio\ and should be predictive of this phenomenon, do not predict this confinement with any of our mixing prescriptions, and \tio\ particles are present throughout the upper atmosphere.

This leads to a contradiction in some of the GCM$+$\carma\ models presented here (the higher-metallicity runs), where \tio\ particles sublimate in the hottest regions of the upper atmosphere, putting Ti back into the gas-phase, where it should subsequently form gaseous TiO (which is excluded from the GCM radiative transfer). Moreover, this effect is important in the \carma\ models, controlling the size distribution of the silicates that dominate the morning-limb cloud opacity, as they grow on top of \tio\ particles. While this does not occur in our best-fitting, low-metallicity models, this still raises an issue for general applications of \carma\ to atmospheres in this regime.

Because this sublimation only occurs in the uppermost atmosphere, a possible resolution is that cold-trapping is more effective in Kepler-12\,b's atmosphere than in our models. This could be caused by overestimating either the mixing strength or the deep temperature. Conversely, if some unmodeled effect were to produce larger particles that settle faster, this would also make cold-trapping more effective \citep[e.g.][]{Parmentier2013}. One way or another, if \tio\ particles do not persist in the upper layers (including as the cores of other species), the tension goes away. Because \tio\ forms the seeds for the most optically important clouds in our model, this could also potentially alleviate our over-damping of the morning spectrum by decreasing the overall cloud mass in the upper atmosphere. With more observations and modeling of planets in this regime, the extent of this tension (and what is required to explain it) will come into clearer focus. 

\section{Conclusion} \label{sec:conclusion}
In this work, we combined temperature structures from cloud-free GCM models with the 2-D-\carma\ cloud microphysics code and \texttt{PICASO} spectral post-processing to interpret the JWST NIRSpec/PRISM asymmetric limb transmission spectra of Kepler-12b as presented by \citetalias{Holmberg2026placeholder}. We summarize our main conclusions here.
\begin{enumerate}
    \item We can qualitatively match the cloud-free evening limb and cloudy morning limb with our 0.1~Z$_{\odot}$ models with \forst\ clouds, but our higher-metallicity models are uniformly too cloudy on the evening limb. The best-match metallicity is roughly consistent with that inferred by the retrievals of \citetalias{Holmberg2026placeholder}, and the best-fitting model produces small ($\lesssim0.1\mu$m) particles on the morning limb, consistent with the retrieval inference. The match to the spectrum is nearly unaffected by the strength of vertical mixing ($\kzz$) over one order of magnitude.
    \item To get this match, we need to manually omit \alo\ opacity, which \carma\ predicts to be present on both limbs in all models in large enough amounts to impact the transmission spectrum. We describe a few possible physical mechanisms to explain the absence of \alo, including cold-trapping through cooler intrinsic temperature or weaker mixing than assumed here, errors in poorly-constrained microphysical parameters, or non-LTE radiative self-sublimation of \alo.
    \item As predicted by \citetalias{Holmberg2026placeholder} based on previous GCM modeling, our GCM models produce a qualitatively similar but significantly smaller limb temperature contrast ($\sim$400 K) than inferred using retrievals ($650_{-140}^{+130}$~K). Our GCM models roughly match the inferred morning limb temperature, but are cooler than the retrieval results on the evening limb by $\sim$250 K (3-4 $\sigma$). This discrepancy qualitatively agrees with the larger H$_2$O features in the evening limb data than in our clear model spectra.
    \item By comparing to 1-D \carma\ models, we show that zonal advection increases the total cloud mass in the upper atmosphere, in line with the results of \citet{PowellZhang20242DCARMA}. In the case of our low-metallicity models, however, we find that the influence of advection helps to clear the evening limb, bringing it more in line with the data constraints. This emphasizes the importance of coupled global dynamics and microphysics in setting cloud properties.
    \item Our 2-D \carma\ models cannot account for the 50 ppm variability measured by \citetalias{Holmberg2026placeholder}, predicting significantly less variation (ppm-level). If the variability is cloud-driven, it must be through a mechanism not included in \carma\ (e.g. fully 3-D transport or radiative feedback).
\end{enumerate}

This work demonstrates the power of limb-resolved transmission spectroscopy with JWST to constrain microphysical cloud models like \carma, as well as the necessity of coupled dynamical-microphysical models to interpret these data. Future work interpreting these and other observations will help to move us toward a more holistic understanding of the complex physics underlying cloud formation and transport in hot giant planet atmospheres.

\begin{acknowledgments}
We thank the anonymous referee for their thoughtful comments, which improved this paper. This work is based in part on observations made with the NASA/ESA/CSA James Webb Space Telescope. The data were obtained from the Mikulski Archive for Space Telescopes at the Space Telescope Science Institute, which is operated by the Association of Universities for Research in Astronomy, Inc., under NASA contract NAS5-03127 for JWST. These observations and this analysis are associated with JWST GO Program 3969 (PIs: N.~Espinoza \& D.~Powell). Support for US investigators in JWST GO Program 3969 was provided by NASA through a grant from the Space Telescope Science Institute, which is operated by the Association of Universities for Research in Astronomy, Inc., under NASA contract NAS5-03127. TK acknowledges funding as part of JWST GO program 3969. TK received travel funding for a collaborative meeting to work on this project through Heising-Simons Foundation grant 2023-4302. MS and MCN thank the Heising-Simons Foundation for their support through 51 Pegasi b fellowships.
TK acknowledges the use of human-supervised AI tools in developing the analysis and visualization code used in the research process and reported in the manuscript, as well as for development of RM-GCM v6.0. Tools used were Anthropic's Claude Opus 5 and Sonnet 5, along with inline autocomplete suggestions from Github Copilot. All text was written by the authors, and responsibility for the final manuscript lies entirely with them.

\end{acknowledgments}

\begin{contribution}
TDK wrote the correlated-k module in the RM-GCM radiative transfer, ran the GCM and \carma\ models, performed the analysis, and prepared the manuscript. MS was the primary scientific advisor for the project and provided feedback on its scope and presentation throughout the project. WC developed the \carmapy\ wrapper and provided TDK with a pre-release version and advice on how to use it. DS and WC provided interpretation and suggestions on the microphysics driving the model results. ER provided feedback on the project and narrative throughout its development. MH reduced the data, performed the analysis to disentangle the limb spectra, provided TDK with the reduced data, and provided advice on how to compare the data and models.
JAW provided the condensation curves for the visualizations in Figures \ref{fig:temperature} \ref{fig:PTprofs}, \ref{fig:grid_mdens}, and \ref{fig:medianradius} (J. A. Weglarz et al., in preparation). All authors additionally provided feedback on the manuscript.



\end{contribution}

%
\facilities{JWST (NIRSpec/PRISM)}

\software{carmapy \citep{Cukier2026carmapy}, RM-GCM \citep{RM-GCM}, numpy \citep{harris2020array}, scipy \citep{2020SciPy-NMeth}, matplotlib \citep{Hunter:2007}, cmcrameri \citep{Rollo_cmcrameri_2024}
}


\appendix
\section{Benchmarking RM-GCM correlated-k radiative transfer}\label{sec:benchmark}
\begin{figure}
    \centering
    \includegraphics[width=0.5\linewidth]{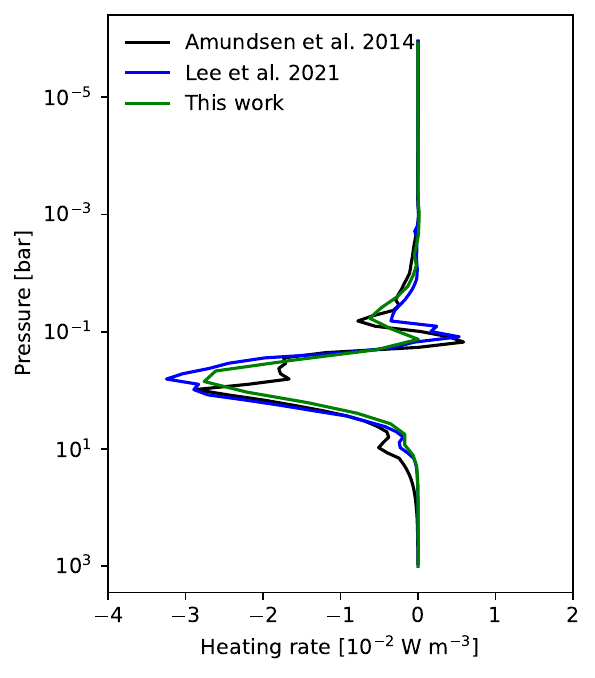}
    \caption{Heating rates computed using our correlated-k scheme computed for the ``Test 2'' setup of \citet{Amundsen2014}, compared to the same test performed using two other codes \citep[][]{Amundsen2014, Lee2021}. All three agree well for this test case.
    }
    \label{fig:benchmarkHR}
\end{figure}

As this is the first application of correlated-k opacities in the RM-GCM radiative transfer, we performed benchmarks of the scheme. First, we computed heating rates for ``Test 2'' of \citet{Amundsen2014}, which uses the \citet{Heng2011} polynomial fit to a nightside profile for HD\,209458\,b from \citep{Iro2005}. As in \citet{Amundsen2014}, the atmosphere is assumed to be in well-mixed gas-phase equilibrium. Our results, displayed in Figure \ref{fig:benchmarkHR}, agree well with the same test performed using SOCRATES \citep{Amundsen2014} and EXO-FMS \citep{Lee2021}.

\begin{figure}
    \centering
    \includegraphics[width=0.7\linewidth]{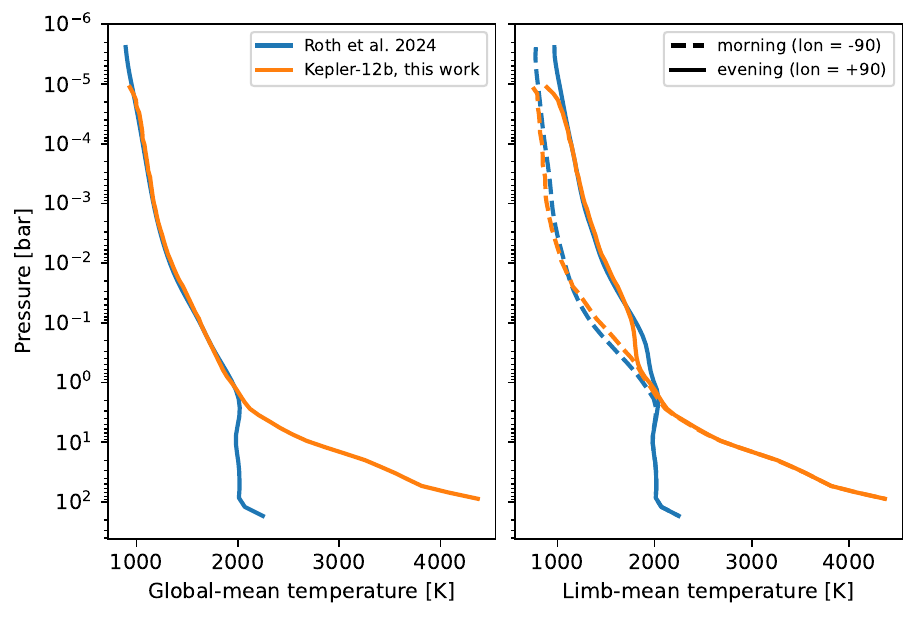}
    \caption{Comparison between global and limb-mean P-T profiles (where limbs are averaged within 10$^{\circ}$ of the limb itself) for our solar-metallicity model and the closest model from the grid of \citet{Roth2024}. The deep atmosphere differs due to different assumed T$_{\rm int}$ (100 vs. 590 K), but otherwise the two models agree well.
    }
    \label{fig:compareRoth}
\end{figure}

We additionally compared our models to the \citet{Roth2024} grid. For this comparison, we use the drag-free, TiO/VO-free model from their GCM grid that is closest to our setup. It has an equilibrium temperature of $T_\mathrm{eq} = 1600$\,K, a planetary radius of $R_\mathrm{p} = 1.3\,R_\mathrm{J}$, a surface gravity of $g = 6.3$\,m\,s$^{-2}$, and an orbital period of $P_\mathrm{orb} = 2.53$\,days (compare to Table \ref{tab:p_params}). We compare the (area-weighted) global- and limb-mean temperature profiles from the two models in Figure \ref{fig:compareRoth}.
Aside from the deep atmosphere, where the Roth model assumes a significantly lower temperature than we do, the two models agree well.

\section{Particle number densities}\label{sec:ndens}
\begin{figure*}
    \centering
    \includegraphics[width=0.9\textwidth]{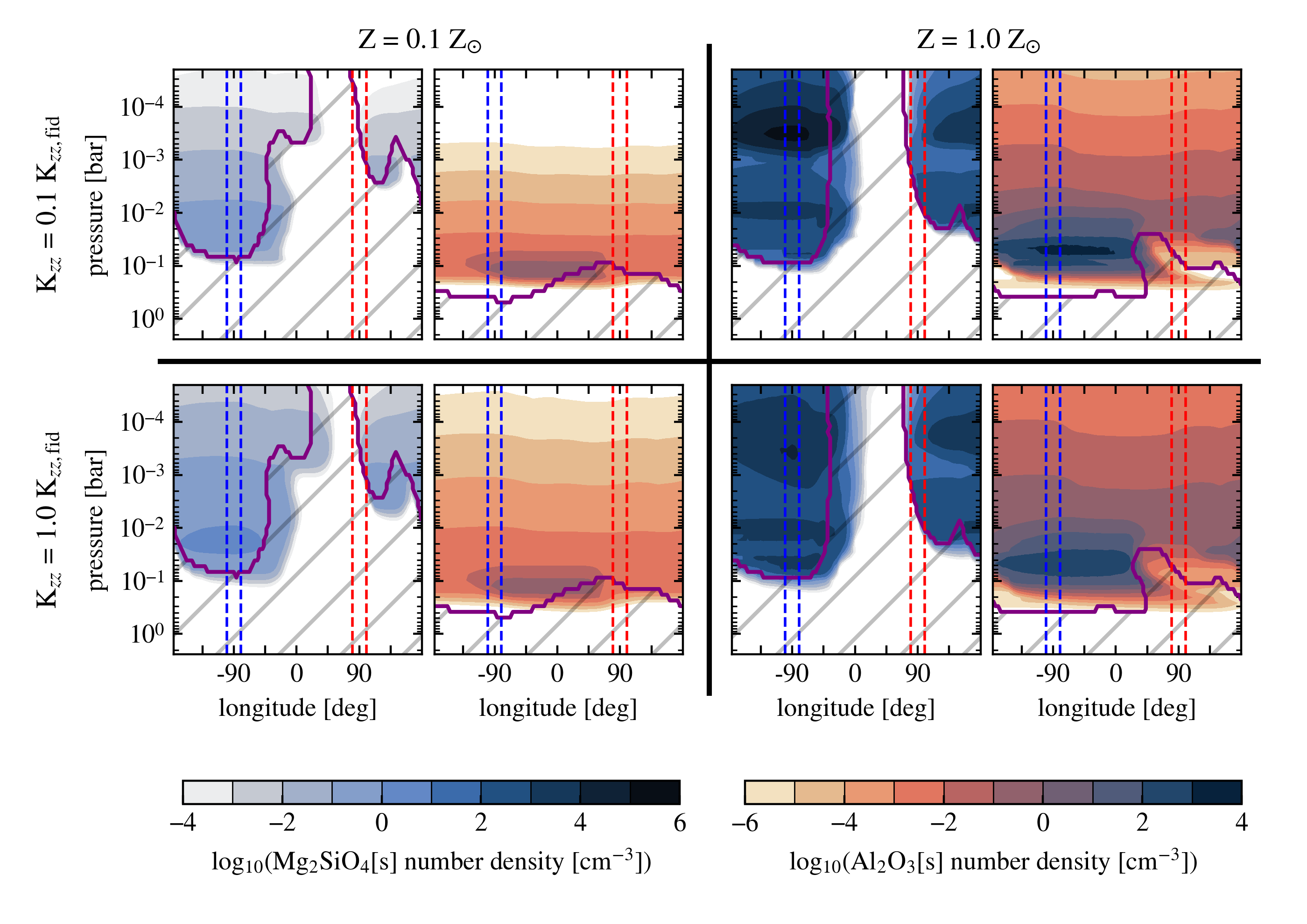}
    \caption{Number densities of \forst\ and \alo\ for the end cases of our model grid. Note that unlike Figures \ref{fig:grid_mdens} and \ref{fig:medianradius}, the two species have different colorbar ranges, due to \alo\ particles being systematically larger (and therefore less abundant for comparable mass) than \forst\ particles. Here, we choose to give each species 10 dex of dynamic range from their respective maxima (rounded up to the nearest power of ten) in their color bars.}
    \label{fig:ndens}
\end{figure*}

In Figure \ref{fig:ndens}, we display the number densities of \alo\ and \forst\ for the same set of models as we did mass densities and median radii in Figures \ref{fig:grid_mdens} and \ref{fig:medianradius}. The trends in number density closely follow the trends established by those figures. Higher metallicity increases the number density of particles globally, and in particular for the region of extremely efficient \forst\ nucleation at $\sim$1 mbar in the 1.0 Z$_{\odot}$ models. Mixing increases the number of particles in the upper atmosphere, but mostly through the increased condensed mass (as particle sizes are broadly similar). Evening limb cloud number densities are significantly lower in the 0.1 Z$_{\odot}$ cases, similarly to cloud mass, but to an even larger extent (see discussion of particle size differences as a function of metallicity in Section \ref{sec:distributions}). Note that despite their significant impact on the evening-limb spectra, \alo\ particle number densities are much lower than \forst\ ones, particularly in the upper atmosphere.

\section{CARMA models with \alo\ adjustments}\label{sec:contactangle}
\begin{figure*}
    \centering
    \includegraphics[width=6in]{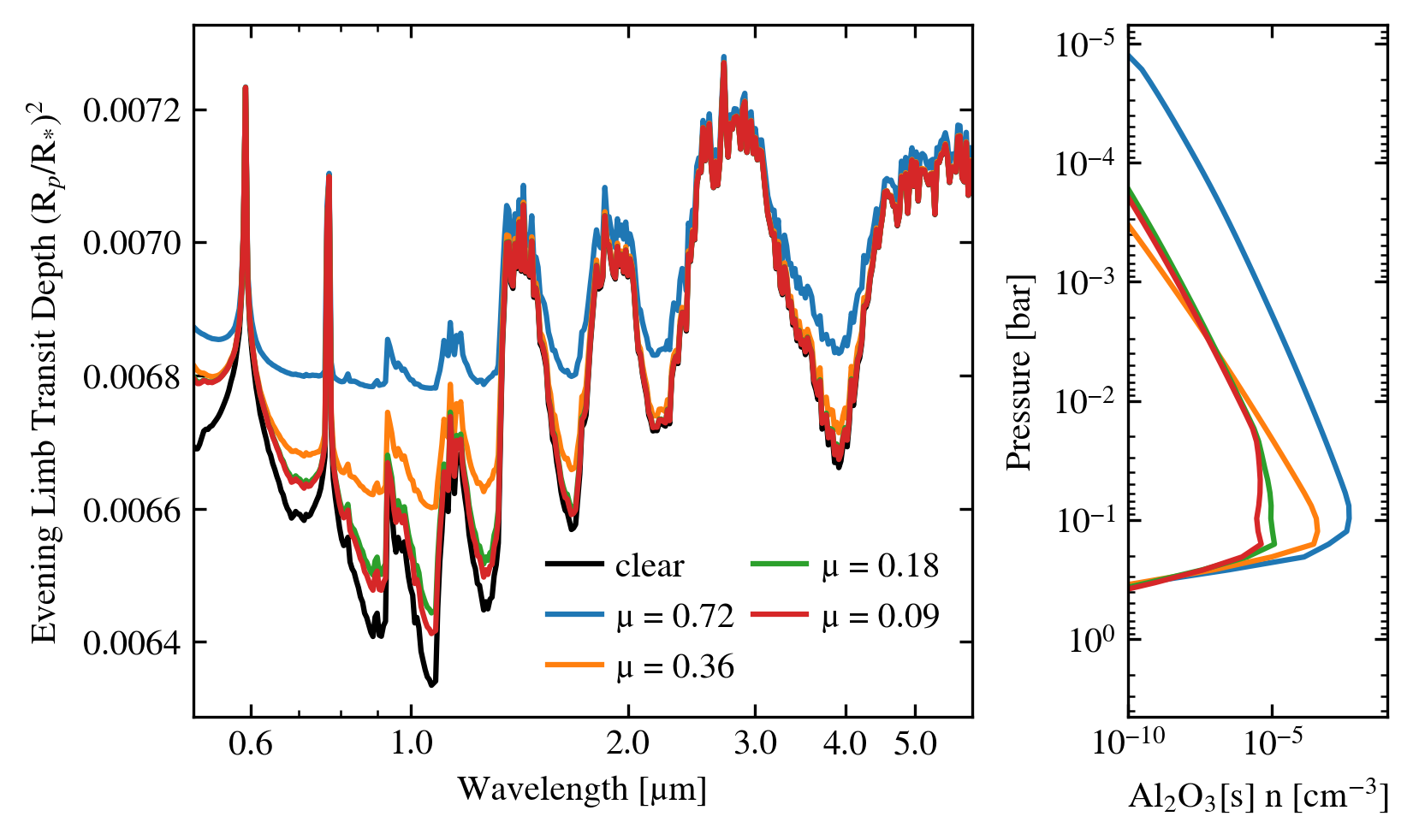}
    \caption{Evening limb spectra produced from \carmapy\ models with our lowest mixing and metallicity assuming different contact angles ($\theta$) for the nucleation of \alo\ on \tio. The fiducial models use $\mu=\cos{\theta}=0.72$, which sets a rough upper bound on the nucleation efficiency. To remove \alo\ from the evening limb spectrum, $\mu$\ would need to be more than a factor of two lower.}
    \label{fig:contactangle}
\end{figure*}

In this work, our models that include \alo\ condensation with our fiducial nucleation efficiency over-damp the evening limb gas features. Here we examine the sensitivity of these models to the contact angle for nucleation for \alo\ on \tio\ (which sets the nucleation rate) and to the deep Al$_2$O$_3$ abundance. In all of these tests, we only examine the 0.1 Z$_\odot$, 0.1 ${\kzz}_{\rm{, fid}}$ model, as it has the combination of being one of the best-fitting models and (due to decreased mixing) the best chance of cold-trapping \alo\ outside of the observed atmosphere. The resulting evening limb spectra for the contact angle tests are presented in Figure \ref{fig:contactangle}. Intuitively, decreasing $\mu$\ and therefore the nucleation efficiency decreases the condensed \alo\ mass in the transmission-probed region. In order to make the spectrum consistent with the essentially clear evening limb data, the cosine of the contact angle would need to be more than a factor of 2 lower than our fiducial value.

\begin{figure*}
    \centering
    \includegraphics[width=6in]{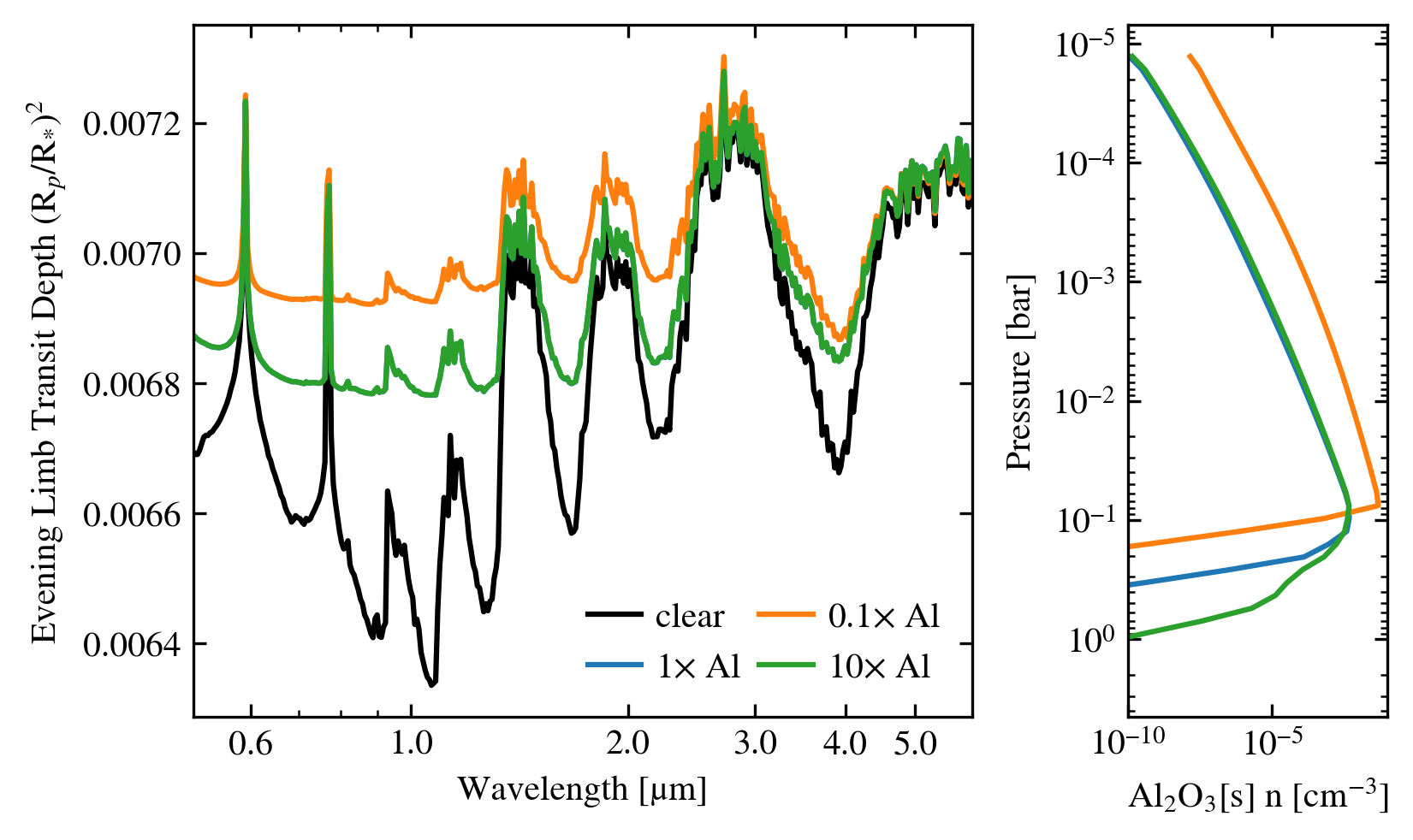}
    \caption{Evening limb spectra produced from \carma\ models with different deep abundances of Al, illustrating the competing effects of cloud-ingredient abundance and cloud-base pressure. Relative to the fiducial model (blue), the model with less Al produces a stronger \alo\ signature in the spectra due to a higher cloud base. Increasing the Al abundance moves the cloud base deeper, but has a negligible impact on the upper-atmosphere cloud abundance.}
    \label{fig:al_abund}
\end{figure*}

We also ran models with both 10 times more and less deep gaseous Al as bounding cases for the variation of its abundance with respect to other elements. The results, presented in Figure \ref{fig:al_abund}, are somewhat counterintuitive. The model with the most upper-atmosphere cloud, and therefore the strongest muting, is actually the one with the most depleted Al. This is because decreasing the Al abundance decreases the supersaturation for a given pressure level, moving the \alo\ cloud base higher in the atmosphere. in the depleted-Al case, this results in less \alo\ mass being confined below the probed region and a stronger spectral signature. In the enhanced-Al case, the cloud base moves to higher pressures, but the competing effects of lower abundance and a deeper cloud base roughly cancel out in this case, leading to similar upper-atmosphere abundance and spectra.

\section{Extending best-fit spectra to longer wavelengths}\label{sec:MIRI}
\begin{figure*}
    \centering
    \includegraphics[width=0.8\textwidth]{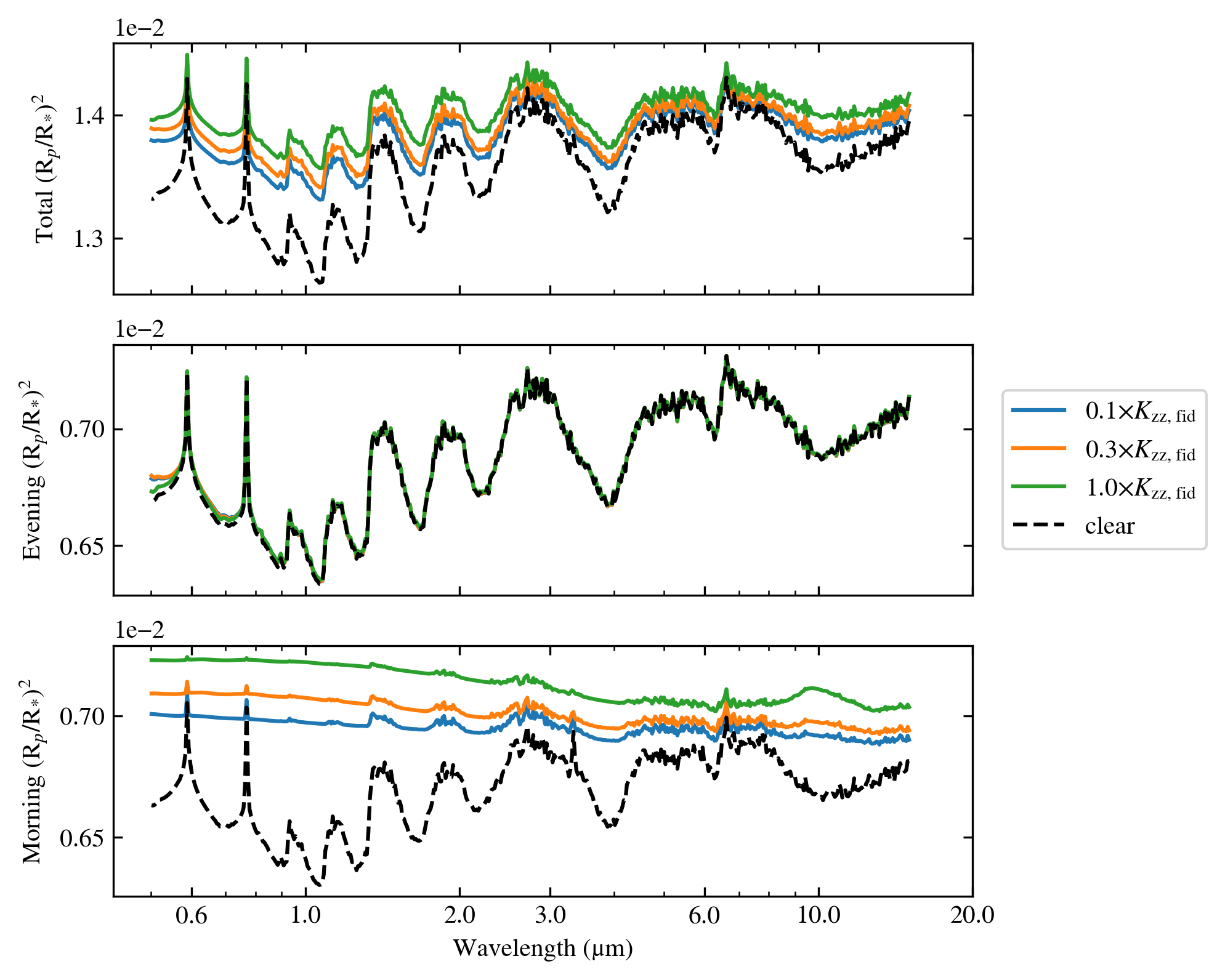}
    \caption{Clear (black) and cloudy (colored) spectra from our 0.1 Z$_{\odot}$ models with \alo\ excluded, extended to 15 $\mu$m. While the low-metallicity models with different $\kzz$ values are not differentiable with NIRspec/PRISM given their similar shapes and the uncertainty in the reference pressure, they do produce distinct \forst\ features at 10 $\mu$m.}
    \label{fig:MIRI}
\end{figure*}

Given the upcoming MIRI transmission spectrum observations of Kepler-12b, here we extend the transmission spectra predictions for the low-metallicity models most compatible with the existing \textit{JWST} NIRSpec/PRISM data (with \alo\ excluded) to longer wavelengths. Figure \ref{fig:MIRI} displays both limb spectra with all three low-metallicity cloudy models, in addition to a clear model, from 0.5-15 $\mu$m. Interestingly, while we cannot differentiate between the modeled mixing strengths in the NIRSpec/PRISM wavelengths, given the reference pressure uncertainty, there are clear differences in the 10 $\mu$m \forst\ feature. If the dominant silicate species on Kepler-12b turns out to be SiO$_2$[s], MgSiO$_3$[s], or crystalline instead of amorphous \forst, the mid-IR silicate feature would of course be significantly altered \citep{Luna2021}. Nevertheless, this emphasizes the sensitivity of multi-wavelength observations to vertical mixing through its impact on particle size distributions. While we do not display models with \alo\ opacity given their poor match to the evening and full-disk data, we note that our models with \alo\ do not produce a detectable mid-IR feature due to the particles being very large.

\bibliography{Kepler12b}{}
\bibliographystyle{aasjournalv7}



\end{document}